\pdfoutput=1
\documentclass[aps,prb,reprint,longbibliography]{revtex4-2}
\usepackage{amsmath,amssymb,graphicx,bm,booktabs,xcolor}
\usepackage[colorlinks=true,allcolors=blue]{hyperref}

\newcommand{\GeSn}{Ge$_{1-x}$Sn$_x$}

\begin{document}

\title{Full Boltzmann-equation model of electron transport in direct-gap \GeSn{} alloys: acoustic bottleneck of energy relaxation in the $\Gamma$ valley and its removal by electron--electron scattering}

\author{Luca Varani}
\email{luca.varani@umontpellier.fr}
\affiliation{IES, Univ Montpellier, CNRS, Montpellier, France}

\date{Draft of \today}

\begin{abstract}
In direct-gap \GeSn{} alloys ($x\gtrsim0.07$) the conduction-band minimum is the $\Gamma$ valley, where intravalley optical-phonon scattering is forbidden and there is no polar coupling: below the L edge, $\Gamma$ electrons exchange energy with the lattice only through quasi-elastic acoustic phonons. We solve the Boltzmann equation with Rode's method, the scattered packet method and Monte Carlo on one set of rates, including Kane bands for $\Gamma$, L and X, strain, first-principles alloy scattering, electron--electron (e--e) scattering and Fermi--Dirac statistics. All parameters are tabulated and the results compared with Hall, Shubnikov--de Haas and first-principles mobility data. Without e--e scattering the energy relaxation time $\tau_\varepsilon$ at $x=0.14$ and 300~K is about $0.5~\mu$s, against a momentum relaxation time $\tau_m$ of 0.4~ps: $\tau_\varepsilon/\tau_m\sim10^6$, $10^5$--$10^6$ times more than in Si, Ge or GaAs. The ohmic regime ends below 1~V/cm, the $\Gamma$ distribution is of the Davydov type and the noise temperature peaks at about $5\times10^3$~K near 4~V/cm. e--e collisions let the hot $\Gamma$ electrons give energy to the L electrons, which pass it to the lattice in picoseconds. At $10^{16}$--$10^{18}$~cm$^{-3}$ this removes the bottleneck: the ohmic regime extends to 60--120~V/cm and $\tau_\varepsilon$ falls to about 50~ps; at $10^{12}$~cm$^{-3}$ it is only 3.5~ns. Degeneracy ($m_\Gamma\approx0.02\,m_0$) lowers the zero-field mobility by up to a factor of three at $10^{18}$~cm$^{-3}$. These results have three consequences: the low-field mobilities of doped layers are not affected by hot-electron effects; energy-balance models need $\tau_\varepsilon\approx10^2\tau_m$, with energy transport nonlocal over about 1~$\mu$m; and at low carrier density the $\Gamma$ electrons cool in nanoseconds to microseconds, not picoseconds as in polar III--V semiconductors.
\end{abstract}

\maketitle

\section{Introduction}\label{sec:intro}
\GeSn{} alloys grown on Si become direct-gap semiconductors for Sn fractions of 7--9\,\% in relaxed layers, and at lower $x$ under tensile strain \cite{Low2012,Rainko2018,Song2019}. Since the demonstration of optically pumped lasing \cite{Wirths2015} they are investigated as a CMOS-compatible group-IV platform for mid-infrared emitters and detectors, and, because the $\Gamma$ mass is small ($m_\Gamma\approx0.02$--$0.03\,m_0$), for high-mobility n-channel electronics \cite{SchulteBraucks2018,Tien2025,Chen2025}. Electron transport in this regime is still poorly understood. First-principles alloy scattering potentials and the alloy-limited mobility have been computed only recently \cite{Sewell2025,SewellThesis}; Hall and quantum mobilities have been measured on a few doped, compressively strained samples \cite{SchulteBraucks2018,Tao2020,Tien2025,Kaul2025,Kaul2026}; field-dependent transport has been treated with a two-valley Boltzmann equation in the relaxation-time approximation \cite{DasThesis,Broderick} and with rate equations \cite{Huang2025}. To our knowledge, no ensemble or single-particle Monte Carlo (MC) study and no deterministic full solution of the Boltzmann equation for electrons in direct-gap \GeSn{} have been published (the MC of Ref.~\cite{Gangwal2025} deals with holes).

One of the aspects examined in detail in this work is a symmetry property of the $\Gamma$ valley of diamond-structure group-IV semiconductors. The conduction states at $\Gamma$ are the antibonding s-like $\Gamma_{2'}$ states (odd under inversion; $\Gamma_7^-$ with spin--orbit coupling) and the crystal has inversion symmetry: the zeroth-order (and first-order) intravalley coupling to optical phonons vanishes \cite{FischettiLaux1996,Ferry1976,Liu2013,SewellThesis}, and, the crystal being nonpolar, there is no Fr\"ohlich interaction. Optical phonons do exist in \GeSn{} and relax the L electrons; it is only their intravalley coupling to $\Gamma$ that vanishes. In Ge this has little consequence for transport, because the $\Gamma$ valley lies 0.14~eV above L and is only visited by hot electrons, which return to L in a few hundred femtoseconds \cite{Claussen2010,Pezzoli2013}. In direct-gap \GeSn{} the situation is reversed: once $E_L-E_\Gamma$ exceeds a few $k_BT$, an electron in $\Gamma$ can exchange energy with the lattice only through acoustic phonons, each collision transferring an energy $\hbar u q\lesssim1$~meV, where $u$ is the longitudinal sound velocity and $q\lesssim2k$ the phonon wave vector ($k$ being the electron wave vector), with nearly equal emission and absorption rates. A simple estimate then suggests that the energy relaxation time $\tau_\varepsilon$ could exceed the acoustic momentum relaxation time $\tau_{ac}$ by a factor of order $k_BT/(m_\Gamma u^2)\sim10^4$; since $\tau_{ac}$ is itself tens of picoseconds, $\tau_\varepsilon$ might reach the sub-microsecond range, whereas the total momentum relaxation time $\tau_m$, dominated by alloy scattering, would remain much shorter. Such a separation between the two relaxation times would itself be unusual. In the common semiconductors the energy and momentum relaxation times are comparable, $\tau_\varepsilon/\tau_m\sim1$--10, because the same optical (polar or nonpolar) and intervalley phonons relax both. In direct-gap \GeSn{} the momentum is relaxed in $\tau_m\approx0.4$~ps (mostly by alloy scattering, which is elastic and does not relax the energy), so that the estimate above implies $\tau_\varepsilon/\tau_m\sim10^6$, two orders of magnitude more than $\tau_\varepsilon/\tau_{ac}$ (Sec.~\ref{sec:relax}). A quasi-elastic regime of this kind, in which the electrons perform a slow random walk in energy, is the one studied by Davydov for electrons in gases \cite{Davydov1936} and is otherwise met in semiconductors only at very low temperature, when optical phonons are frozen out \cite{Reggiani1985}; here it would occur at room temperature. This long $\tau_\varepsilon$ would be a prediction of the single-particle model of scattering, in which each electron interacts independently with phonons and disorder (alloy, impurities) and electron--electron collisions are absent; it is not yet a measured quantity. Its robustness against mechanisms absent from that model is another important point discussed in this work. If the energy relaxation of the $\Gamma$ electrons were indeed limited to this slow acoustic channel, which we call the acoustic bottleneck, and no other mechanism intervened, the consequences for transport would be important:
\begin{enumerate}
\item The electron gas in $\Gamma$ heats up at fields of the order of 1~V/cm. The ohmic regime, which in Ge or GaAs extends to hundreds of V/cm, is reduced by two orders of magnitude. Low-field ``mobilities'' extracted from devices or from Hall bars biased at ordinary fields may therefore already be hot-electron quantities, which could contribute to the scatter of the measured values \cite{SchulteBraucks2018,Tao2020,Tien2025}.
\item The hot $\Gamma$ electrons transfer to the heavy L valleys at very low fields. Relaxation-time calculations found a transferred-electron negative differential mobility \cite{RidleyWatkins1961,Hilsum1962,Gunn1963} with threshold fields of order 10~V/cm \cite{DasThesis}; in our full single-particle model the velocity--field curve stays monotonic; with e--e scattering the transfer becomes abrupt (Sec.~\ref{sec:ee}).
\item The diffusion coefficient and the noise temperature depart from their equilibrium values at the same small fields, and the noise temperature reaches several thousand kelvin (Sec.~\ref{sec:noise}); the slow energy mode should also appear as an excess, low-frequency component of the current noise.
\item Because the acoustic channel is so weak, the result is very sensitive to any additional mechanism that can cool the $\Gamma$ electrons: electron--electron scattering with the cold, heavy electrons in L (in doped samples $n_L\gg n_\Gamma$ \cite{Kaul2025,Kaul2026}), optical-phonon scattering activated by the alloy disorder (disorder-activated modes are seen in Raman spectra \cite{Tanner2021}), and two-phonon processes \cite{EshoMinnich2023}. The magnitude of the effect is therefore measurable and informative. We show below that the first of these mechanisms is decisive.
\item The separation of time scales has direct consequences for transport models: the energy relaxation length $\lambda_\varepsilon=(D\tau_\varepsilon)^{1/2}$ is of order 0.1~mm, so that energy transport is nonlocal in any device, and the hydrodynamic or energy-balance closures, which usually rely on $\tau_\varepsilon$ and $\tau_m$ of the same order, must be reconsidered.
\item For photodetectors under weak illumination, and in depleted regions, carriers photoexcited into $\Gamma$ could remain hot for a long time; at the densities of lasers, e--e and electron--hole scattering are expected to shorten $\tau_\varepsilon$ well below the radiative lifetime.
\end{enumerate}

Electron--electron scattering changes this picture. A binary collision conserves the energy of the pair and does not, by itself, give energy to the lattice. In direct-gap \GeSn{} at 300~K, however, a large part of the electrons is in the L valleys (45\,\% at $x=0.14$), where optical and intervalley phonons relax the energy in picoseconds. Collisions between hot $\Gamma$ electrons and cold L electrons thus open a bridge $\Gamma\xrightarrow{\text{e--e}}\text{L}\xrightarrow{\text{phonons}}$ lattice, and collisions among $\Gamma$ electrons refill the tail above the threshold for intervalley phonon emission (Sec.~\ref{sec:ee}). With screened e--e scattering in the scattered packet method (SPM) and in the MC we find that this bridge removes the bottleneck at all the densities of practical interest, and is still active at $10^{12}$--$10^{13}$~cm$^{-3}$: the sub-microsecond $\tau_\varepsilon$ and the end of the ohmic regime below 1~V/cm are properties of the dilute limit, while at $n=10^{16}$--$10^{18}$~cm$^{-3}$ the ohmic regime extends to 60--120~V/cm and $\tau_\varepsilon\approx50$~ps, still about $10^{2}$ times $\tau_m$. Besides e--e scattering, the electron density acts through degeneracy: because $m_\Gamma\approx0.02\,m_0$, the effective density of states of the $\Gamma$ valley is only about $7\times10^{16}$~cm$^{-3}$ at 300~K, and at $x=0.14$ the Fermi level reaches the $\Gamma$ band edge already at a total density of $1.6\times10^{17}$~cm$^{-3}$; above it the Pauli principle pushes electrons into the low-mobility L valleys (Sec.~\ref{sec:fd}).

In this paper we quantify these effects with a model whose parameters are taken, wherever possible, from first-principles calculations and measurements, and we solve the Boltzmann equation with three complementary methods that share the same scattering rates, each used where it is most accurate and checked against the others where their ranges overlap (Sec.~\ref{sec:methods}): Rode's method for the ohmic mobility and the Hall factor; the deterministic SPM \cite{Nougier1994} at low fields, because it gives noise-free steady states and fluctuation spectra at arbitrarily small fields and the relaxation rates directly as eigenvalues of the transport operator; and the MC at high fields, with an ensemble version that includes e--e scattering and Pauli blocking. Section~\ref{sec:model} describes the model and Appendix~\ref{app:model} lists all the parameters; Sec.~\ref{sec:methods} describes the methods and their limits, with the numerical details in Appendix~\ref{app:num}; Sec.~\ref{sec:valid} compares the model with the available theory and experiments; Sec.~\ref{sec:results} presents the single-particle results (energy relaxation, end of the ohmic regime, distribution function, diffusion and noise near equilibrium), then the effect of e--e scattering (Sec.~\ref{sec:ee}) and of degeneracy (Sec.~\ref{sec:fd}); Sec.~\ref{sec:disc} discusses the consequences.

\section{Model}\label{sec:model}

\begin{figure*}[p]
\centering\includegraphics[width=0.97\textwidth]{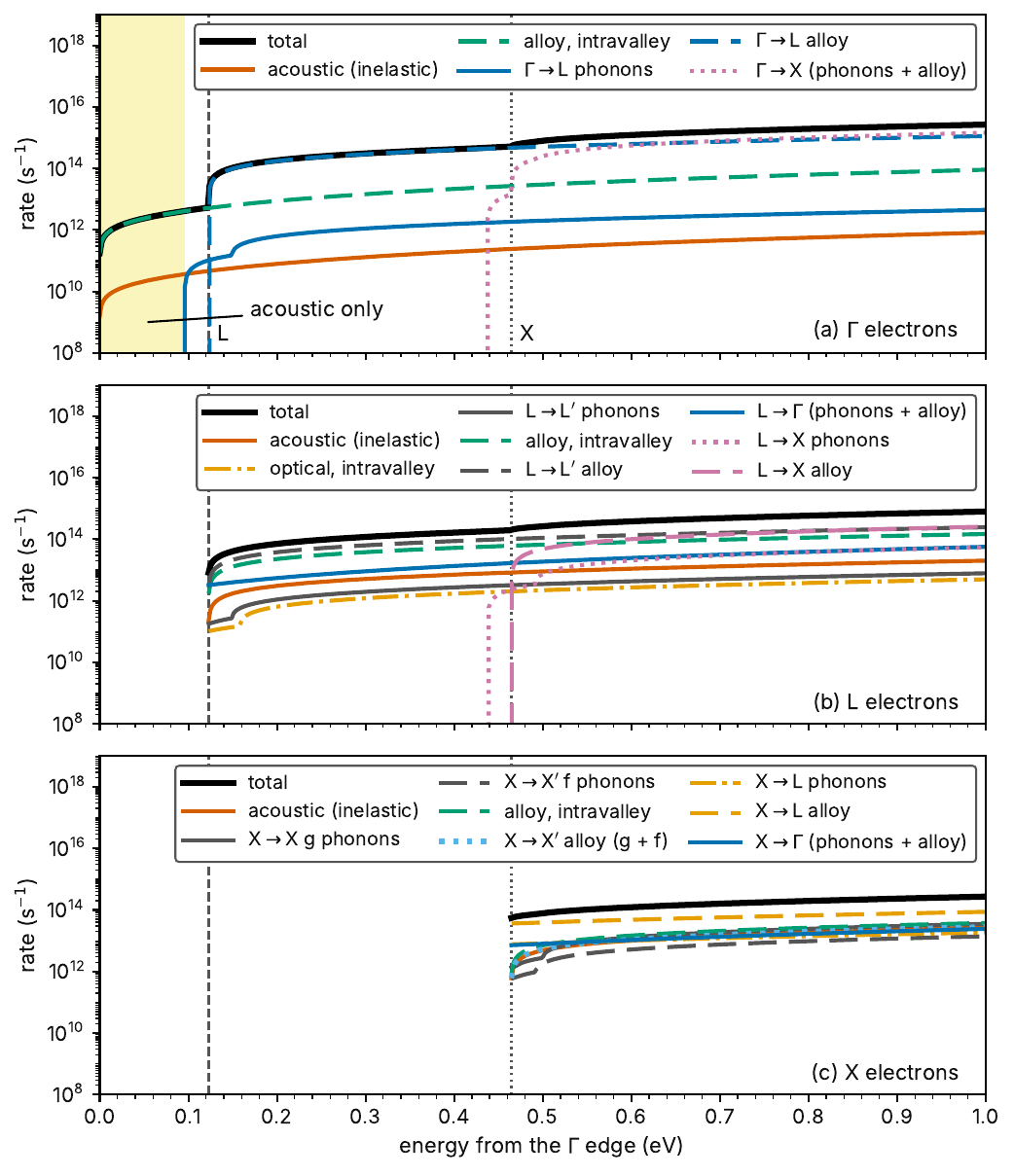}
\caption{Scattering rates at 300~K for relaxed Ge$_{0.86}$Sn$_{0.14}$ vs energy from the $\Gamma$ edge, without impurities: (a) $\Gamma$, (b) L and (c) X electrons, emission and absorption summed; thick black line: total rate. Shaded: energies below $E_L-E_\Gamma-\hbar\omega_{\Gamma L}$, where a $\Gamma$ electron exchanges energy with the lattice only through acoustic phonons (the intravalley alloy scattering, which dominates the momentum relaxation, is elastic); dashed: L edge; dotted: X edge. The $\Gamma\to$L phonon channel opens by absorption at the end of the shaded region and by emission 27~meV above the L edge. Above the X edge the L$\to$X alloy term is 10--33\,\% of the L rate.}\label{fig:rates}
\end{figure*}

The model is that of Ge in the formulation of Jacoboni \textit{et al.} \cite{Jacoboni1981}, extended to the alloy: three sets of nonparabolic (Kane) valleys, L (4), $\Gamma$ (1) and X ($\Delta$, 6), with band edges, masses and nonparabolicities that depend on composition (the band edges and the $\Gamma$ parameters also on biaxial strain); inelastic intravalley acoustic scattering, intravalley optical scattering in L, intervalley phonons, first-principles intra- and intervalley alloy scattering \cite{Sewell2025}, and screened (Brooks--Herring) ionized-impurity scattering. The formulas, the parameters and their sources are given in Appendix~\ref{app:model}; here we summarize the features that control the energy relaxation, and show the resulting scattering rates in Fig.~\ref{fig:rates}.

\paragraph{Electron--electron scattering and Fermi--Dirac statistics.} Screened electron--electron collisions (SPM and MC) and Fermi--Dirac statistics (Pauli blocking in the SPM and MC, directly in Rode's method) are optional parts of the model (Sec.~\ref{sec:meth-ee}); the two are combined only in the ensemble MC. The results of Sec.~\ref{sec:results} that precede Sec.~\ref{sec:ee} are obtained without them (dilute limit, Boltzmann statistics); their effects are shown in Secs.~\ref{sec:ee} and \ref{sec:fd}.

\paragraph{Not included.} Disorder-activated optical scattering, the second-order optical coupling in $\Gamma$ (which changes $\tau_\varepsilon$ by about 1\,\%, Appendix~\ref{app:model}), two-phonon processes, impact ionization (to our knowledge, no data for GeSn electrons) and plasmons, whose possible role is discussed in Sec.~\ref{sec:disc}; the strain splitting of the X valleys, which are populated only at the highest fields; and holes (unipolar n-type transport).

\paragraph{Analytical valleys.} We use nonparabolic valleys rather than a full-band description for three reasons. (i) The results concern electrons within a few tenths of an eV of the band minima: up to 20~kV/cm the mean energy stays below 0.29~eV from the $\Gamma$ edge (Appendix~\ref{app:num}), where nonparabolic Kane valleys are an adequate description. (ii) The dominant mechanism, alloy scattering, is known from first principles only through potentials at the valley minima \cite{Sewell2025}, so a full-band treatment would not make it more accurate. (iii) The acoustic bottleneck is controlled by energy exchanges $\hbar uq<1$~meV over microseconds; the analytical dispersion allows the SPM and the master equation to resolve them with an exact density of states, and the eigenvalue solver to reach the slowest mode directly. A full-band description becomes necessary at higher energies, for impact ionization (Sec.~\ref{sec:ii}).

\paragraph{Status of the parameters.} The form of the scattering model is that of Ge and is well established; the values are known with very different confidence. (i) Reasonably solid: gaps, valley separations and masses vs $x$ and strain \cite{Rainko2018,Low2012}, although the composition of the $\Gamma$--L crossover differs by about 0.01 among models (Appendix~\ref{app:model}), and the acoustic deformation potentials, taken from Ge \cite{Jacoboni1981}. (ii) Computed from first principles but not measured: the intra- and intervalley alloy potentials \cite{Sewell2025,SewellThesis} and the $\Gamma$--L phonon coupling \cite{Sewell2025spin}; they are used as published, not adjusted. With them the first-principles calculation gives 2085~cm$^2$/Vs at 300~K for $x=0.12$ \cite{SewellThesis}, above the measured 1500~cm$^2$/Vs \cite{Tien2025} (see also the Hall-factor discussion in Sec.~\ref{sec:valid}). (iii) Not quantified for GeSn: disorder-activated optical scattering in $\Gamma$ and two-phonon processes. Electron--electron scattering (intra-$\Gamma$ and $\Gamma$--L) is computed in this work in the Born approximation with Debye screening (Secs.~\ref{sec:meth-ee} and \ref{sec:ee}); it contains no adjustable parameter, since the screening length follows from the density. The measured mobilities test the model only near equilibrium; no experiment has yet tested it at finite field.

\paragraph{Characteristic energies.} For relaxed Ge$_{0.88}$Sn$_{0.12}$ at 300~K the model gives $E_L-E_\Gamma=89$~meV (71~meV for the sample of Ref.~\onlinecite{Tien2025}, $x=0.129$, $\varepsilon_\parallel=-0.42\,\%$) and $E_g=0.43$~eV. A $\Gamma$ electron with energy below $E_L-E_\Gamma-\hbar\omega_{\Gamma L}\approx62$~meV ($\hbar\omega_{\Gamma L}=27$~meV) cannot reach L even by absorbing a phonon, and the elastic $\Gamma\to$L alloy channel opens only at $E_L-E_\Gamma$. In this acoustic-only window, $0\le\varepsilon<E_L-E_\Gamma-\hbar\omega_{\Gamma L}$, the only energy-exchanging process is acoustic. At 300~K the window is $2.4\,k_BT$ wide, so most of the $\Gamma$ electrons lie inside it (about 80\,\% for a parabolic band), but part of the electrons are in L or above the threshold, which shortens the effective $\tau_\varepsilon$. At $x=0.14$ the separation is 123~meV and the window about 96~meV [Fig.~\ref{fig:rates}(a)]; tensile strain also raises it (Appendix~\ref{app:model}).

\paragraph{Scattering rates.} Figure~\ref{fig:rates} shows the rates of all the mechanisms of the model as functions of the energy measured from the $\Gamma$ edge, for relaxed Ge$_{0.86}$Sn$_{0.14}$ at 300~K without impurities, separately for electrons in the $\Gamma$ (a), L (b) and X (c) valleys; for each mechanism emission and absorption are summed. (a) In the $\Gamma$ valley the total rate is dominated by intravalley alloy scattering, $1.5\times10^{12}$~s$^{-1}$ at $\varepsilon=k_BT$ and $3.9\times10^{12}$~s$^{-1}$ at 90~meV. This mechanism is elastic: it randomizes the momentum but exchanges no energy. The acoustic rate is two orders of magnitude smaller ($1.4\times10^{10}$~s$^{-1}$ at $k_BT$, about 1\,\% of the total), each collision exchanges at most $\sim$1~meV, and there is no intravalley optical channel; in the shaded region (the acoustic-only window, below 96~meV) acoustic phonons are therefore the only energy-exchanging process. At 96~meV the absorption of a $\Gamma$--L phonon opens the first inelastic channel to L, with a small rate ($\approx10^{11}$~s$^{-1}$); at the L edge (123~meV, dashed) the elastic $\Gamma\to$L alloy channel opens and the total rate jumps by more than an order of magnitude, to $5.6\times10^{13}$~s$^{-1}$ at 130~meV and $10^{14}$~s$^{-1}$ at 150~meV, because of the large density of states of the four L valleys: a $\Gamma$ electron that reaches the L edge leaves $\Gamma$ within $\sim$10--20~fs. Transfer to X starts only near the X edge (0.46~eV, dotted).

(b) The L electrons scatter much more often: at $k_BT$ above the L edge the total rate is $4\times10^{13}$~s$^{-1}$, dominated by intravalley and intervalley (L$\to$L$'$, from one L valley to one of the other three) alloy scattering ($1.3$ and $2.1\times10^{13}$~s$^{-1}$), and, unlike $\Gamma$, they exchange energy with the lattice through intravalley optical ($1.4\times10^{11}$~s$^{-1}$) and L$\to$L$'$ phonons ($2.7\times10^{11}$~s$^{-1}$), each collision transferring a phonon energy of tens of meV, which relaxes their energy in picoseconds; the L$\to\Gamma$ return rate is $4\times10^{12}$~s$^{-1}$. (c) The X electrons scatter at $7\times10^{13}$~s$^{-1}$ at $k_BT$ above the X edge, three quarters of it back to L and $\Gamma$ (phonons and alloy), and, like the L electrons, they exchange energy efficiently with the lattice; since they are quickly returned to the lower valleys, the X valleys are populated only at the highest fields considered (Sec.~\ref{sec:results}).

The contrast between panels (a) and (b), elastic scattering with only a weak quasi-elastic energy loss in $\Gamma$ against strong inelastic scattering in L, is the origin of the slow energy relaxation of $\Gamma$ electrons discussed in Sec.~\ref{sec:relax}, and of the role of the L electrons as an energy sink when electron--electron scattering couples the two populations (Sec.~\ref{sec:ee}).

\section{Methods}\label{sec:methods}
The three solvers use the same scattering tables, built on a common energy mesh up to 1.5~eV; for the single-particle model the differences between them are therefore numerical, not physical. With e--e scattering the two treatments differ also in the approximations (Sec.~\ref{sec:meth-ee}).

\begin{figure*}[!t]
\centering\includegraphics[width=0.62\textwidth]{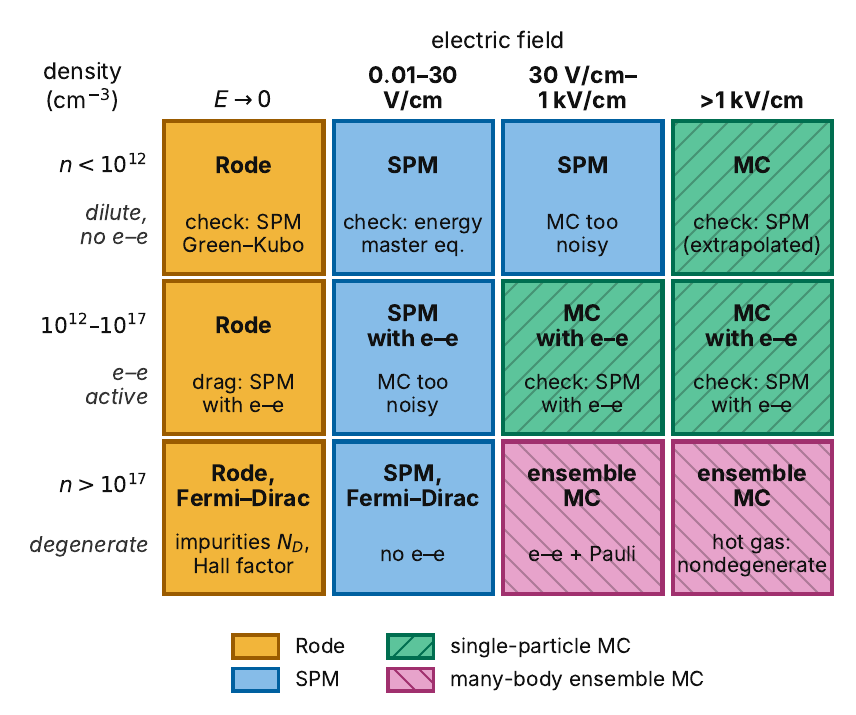}
\caption{Solver used for each range of electric field and electron density (relaxed \GeSn{}, 300~K): main method (bold) and check. Colors and hatching identify the method: Rode (orange), SPM (blue), single-particle MC (green, hatched), many-body ensemble MC with e--e scattering and Pauli blocking (pink, hatched). The field range is limited to 20~kV/cm (impact ionization, Sec.~\ref{sec:disc}).}\label{fig:methods}
\end{figure*}

Figure~\ref{fig:methods} summarizes which solver gives the results in each range of field and density, and which one is used as a check. Rode's method is exact at $E\to0$ and is the reference for the ohmic mobility, also with Fermi--Dirac statistics, impurities and the Hall factor. The SPM covers the low fields, where the drift velocity is a small fraction of the thermal velocity and the MC would need prohibitive statistics; in the dilute limit its zero-field energy relaxation is checked against an independent master equation in energy (Sec.~\ref{sec:relax}). Above about 1~kV/cm the single-particle MC is the reference and the SPM agrees with it after extrapolation in the grid (Appendix~\ref{app:num}); with e--e scattering the MC is the reference from 30~V/cm, and the many-body ensemble MC is used when e--e scattering and degeneracy must be combined. All results are limited to fields up to 20~kV/cm. Above this field the mean energy of the electrons approaches the gap ($E_g=0.38$~eV at $x=0.14$) and impact ionization, for which, to our knowledge, no measured or computed coefficients exist for \GeSn{}, can no longer be excluded; a provisional estimate with a Keldysh rate is given in the Discussion (Sec.~\ref{sec:disc}).

\subsection{Scattered packet method (low fields)}
The SPM \cite{Nougier1994,Vaissiere1992,Diyadi2006} solves the time-dependent, spatially homogeneous Boltzmann equation by propagating the distribution function on a grid of cells in $\mathbf k$ space ($N_k$ shells in $k$ and $N_\mu$ cells in $\mu=\cos\theta$ per valley, with azimuthal symmetry about the field). Over a time step $\Delta t$
\begin{equation}
f(t+\Delta t)=V\,C\,f(t),
\end{equation}
where $f$ is the vector of the cell populations and $C$ and $V$ are the collision and drift matrices; $P=VC$ conserves charge and gives the Maxwell--Boltzmann distribution at zero field to machine precision. Steady states, transients, relaxation modes (hence $\tau_\varepsilon$) and correlation functions (diffusion and noise) all follow from the same matrix, without statistical noise \cite{KuhnReggianiVarani1992}; the numerical details are given in Appendix~\ref{app:num}.

The SPM is needed at low fields in \GeSn{} for two reasons. At 0.1--10~V/cm the electron gas is already hot, but the drift velocity is a tiny fraction of the thermal velocity and the slowest energy mode lasts about half a microsecond: a Monte Carlo estimate of $v/E$ would need $\gtrsim10^{10}$ free flights per particle and would still be noisy, whereas for an eigenvalue solver the slow mode is no obstacle. Moreover, the transfer to L is controlled by the few $\Gamma$ electrons that reach the L edge, i.e.\ by the tail of a strongly non-Maxwellian (Davydov-like \cite{Davydov1936}) distribution, which the SPM resolves over many decades.

\subsection{Monte Carlo (high fields and many-body effects)}
The single-particle MC \cite{JacoboniReggiani1983,JacoboniLugli1989,Kosina2000,Vasileska2010} uses the same tables and is the reference above $\sim$1~kV/cm, where the $\Gamma$ electrons reach the L edge in a few picoseconds, transfer to L and return through the L--$\Gamma$ alloy channel, so that the steady state is reached quickly. At lower fields it does not reach the steady state in practical times: at $x=0.14$ only 8\,\% of the electrons are in $\Gamma$ after 28~ns, against 55\,\% at equilibrium.

\subsection{Rode's method (zero-field limit)}
The linearized Boltzmann equation is solved by Rode's iteration \cite{Rode1975} for each valley with the same rates, for arbitrary degeneracy. With the driving term $F=eE$ it gives the drift mobility and the Hall factor. The weak-field Hall mobility is obtained at first order in $B$: the Lorentz force acting on the field-induced perturbation drives a second one, perpendicular to $E$ and $B$, computed with the same iteration; $\mu_H=\sigma_{xy}/(\sigma B)$ is summed over all valleys, so mixed $\Gamma$--L conduction is included, and $r_H=\mu_H/\mu$. The anisotropy of the L valleys is neglected (in Ge it would lower their Hall factor by about 20\,\%), a minor approximation because the $\Gamma$ electrons dominate $\mu_H$. The inelastic acoustic scattering is treated as elastic, a very good approximation for the linear response (the inelastic treatment changes the mobility of Ge by at most 2\,\%). Rode's method is the reference for $E\to0$ and for the comparison with Hall data, since it includes the energy dependence of the relaxation times in each valley and the two-valley mixing.

\subsection{Electron--electron scattering and degeneracy}\label{sec:meth-ee}
Electron--electron scattering is treated as binary collisions through a Debye-screened Coulomb potential, $\beta^2=e^2n/(\epsilon_sk_BT)$ (static screening at the lattice temperature $T$, adequate near equilibrium, where $\tau_\varepsilon$ is extracted), in the Born approximation, without exchange and without plasmons \cite{JacoboniLugli1989}. Each electron stays in its valley (intravalley and $\Gamma$--L pairs), the kinetic energy of the pair is conserved, and detailed balance holds also for the nonparabolic bands (Appendix~\ref{app:num}). Fermi--Dirac statistics is included through Pauli blocking in the SPM and in the MC, and directly in Rode's method, with Thomas--Fermi screening of the impurities. e--e scattering and Pauli blocking are combined only in the many-body ensemble MC, in which pairs of electrons of the ensemble collide (Appendix~\ref{app:num}).

\section{Validation of the model}\label{sec:valid}
\begin{figure*}[!t]
\includegraphics[width=\textwidth]{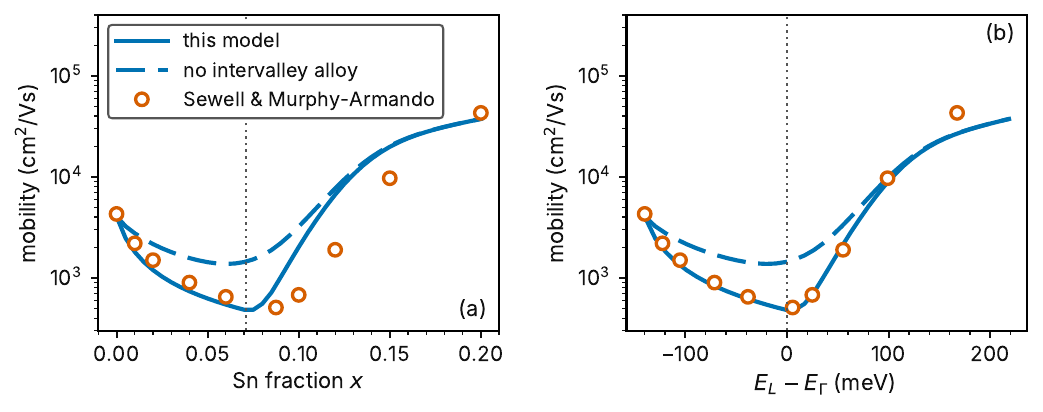}
\caption{Rode drift mobility of relaxed, undoped \GeSn{} at 300~K (a) vs $x$ and (b) vs $E_L-E_\Gamma$, with (solid) and without (dashed) intervalley alloy scattering; dotted: $\Gamma$--L crossing; circles: first-principles Boltzmann-equation solution of Ref.~\cite{Sewell2025} (read from their Fig.~2), placed in (b) at their own $E_L-E_\Gamma$ (same end points, $b_\Gamma-b_L\approx1.1$~eV from their crossing at $x=0.084$).}\label{fig:rode}
\end{figure*}

\paragraph{Alloy-limited mobility.} Figure~\ref{fig:rode} shows the Rode drift mobility of relaxed, undoped \GeSn{} at 300~K. It falls from 4100~cm$^2$/Vs in Ge to a minimum of 480~cm$^2$/Vs at $x=0.075$, where $E_L-E_\Gamma=+8$~meV, and rises to 6700 and 15\,000~cm$^2$/Vs at $x=0.12$ and 0.14 as the electrons move into $\Gamma$. Without the intervalley alloy terms the mobility at $x=0.075$ would be 1500~cm$^2$/Vs: the minimum is produced by $\Gamma$--L alloy scattering, which is strongest where the two valleys are degenerate. Sewell and Murphy-Armando find a minimum of 510~cm$^2$/Vs at $x=0.0875$ \cite{Sewell2025}, 5\,\% above ours. At the same $x$ our mobility is up to 3.5 times theirs between $x=0.09$ and 0.15, because the $\Gamma$--L crossing is at $x=0.071$ in our band structure and at 0.084 in theirs (same end points, different bowing parameters: $b_\Gamma-b_L=1.44$~eV at 300~K from Ref.~\cite{Rainko2018} against about 1.1~eV from Ref.~\cite{Mukhopadhyay2017}); shifting our curve by 0.013 in $x$, or plotting both against $E_L-E_\Gamma$ [Fig.~\ref{fig:rode}(b)], removes most of the difference: with their $E_L-E_\Gamma$ computed from the same end points and their bowing, the two mobilities agree within about 10\,\%. Below the crossing our mobilities are slightly lower because of the L conductivity mass ($0.120$ against $0.109\,m_0$, from the Ge transverse mass 0.082 of Ref.~\cite{Jacoboni1981} against their 0.074) and of the phonon parameters (4070 against 4300~cm$^2$/Vs already in Ge). The only exception is $x=0.20$, 170~meV above the crossing, where our mobility is 40\,\% lower than theirs; we attribute this difference to the $\Gamma$ band parameters of the two Kane fits.

\begin{figure}
\includegraphics[width=\columnwidth]{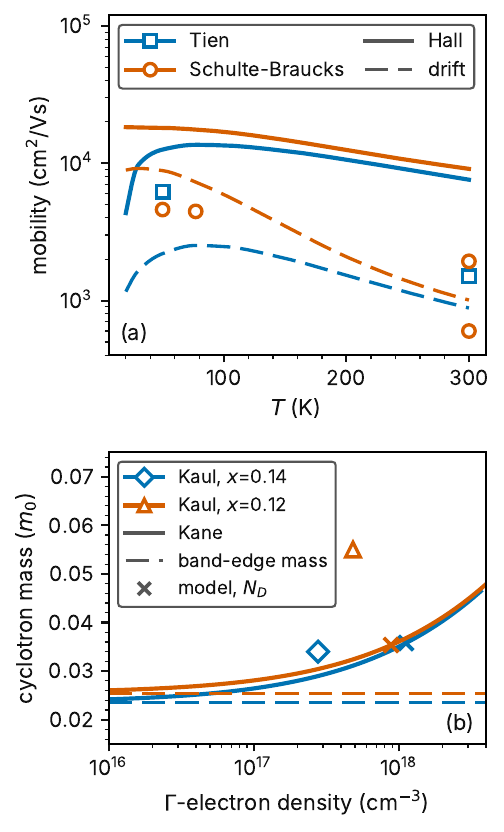}
\caption{(a) Hall (solid) and drift (dashed) mobility vs temperature from Rode's method (Fermi--Dirac statistics, $N_D=n$) for the layers of Refs.~\cite{Tien2025} and \cite{SchulteBraucks2018} (parameters in Table~\ref{tab:exp}); open symbols: measured Hall mobilities; the two circles at 300~K are the epitaxial (600~cm$^2$/Vs) and the GeSn-on-insulator layer (1930~cm$^2$/Vs). Lines are monotone cubic interpolations through the computed points. (b) Cyclotron mass at the Fermi level vs $\Gamma$-electron density for the Shubnikov--de Haas layers of Ref.~\cite{Kaul2025} ($x=0.14$, $\varepsilon_\parallel=-0.5\,\%$; $x=0.12$, $-0.44\,\%$), model $\Gamma$ band at 10~K: Kane mass (solid) and band-edge mass (dashed); open symbols: measured masses at the density given by the oscillation frequency; crosses: model Fermi level for the nominal doping ($3$ and $3.5\times10^{19}$~cm$^{-3}$).}\label{fig:hall}
\end{figure}

\paragraph{Hall mobility of doped, strained layers.} Measured Hall mobilities must be compared with the Hall mobility of the model, not with its drift mobility: in the two-valley gas the few, very mobile $\Gamma$ electrons dominate $\mu_H$, and the Hall factor $r_H=\mu_H/\mu$ is large (6.5 for relaxed, undoped Ge$_{0.88}$Sn$_{0.12}$ at 300~K). Figure~\ref{fig:hall} compares the model with two compressively strained, doped layers (Table~\ref{tab:exp}). The Hall mobility of the model exceeds the measured one by a factor of 2--5 for the layer of Tien \textit{et al.} \cite{Tien2025} (12\,600 against 6200~cm$^2$/Vs at 50~K, 7600 against 1500~cm$^2$/Vs at 300~K) and of 4--15 for that of Schulte-Braucks \textit{et al.} \cite{SchulteBraucks2018} (18\,100 against 4600~cm$^2$/Vs at 50~K, 9100 against 600--1930~cm$^2$/Vs at 300~K), and it decreases less with temperature (by a factor of 1.7 between 50 and 300~K, against 4.1 measured for the first layer).

At 300~K the measured values are instead close to the drift mobility of the model (880 and 1000~cm$^2$/Vs): the layers behave as if the contribution of the $\Gamma$ electrons were largely suppressed ($r_H\approx1$--2). Because $r_H$ is large, any additional scattering of the $\Gamma$ electrons reduces $\mu_H$ much more than $\mu$. The model gives the limit of an ideal alloy containing only the ionized donors that supply the electrons; it does not include the point defects of these layers ($\sim10^{17}$~cm$^{-3}$ \cite{SchulteBraucks2018}), compensating acceptors, interface scattering in thin layers or parallel conduction. A strong reduction of the $\Gamma$ mobility is consistent with the values of 2000--3500~cm$^2$/Vs deduced at low temperature from Shubnikov--de Haas and quantum-mobility measurements \cite{Kaul2025,Kaul2026}, several times below the alloy-limited $\Gamma$ mobility of the model (a qualitative comparison only, since quantum mobilities weight all scattering angles equally and are measured in degenerate layers). The faster decrease of the measured $\mu_H$ with temperature may indicate a smaller $E_L-E_\Gamma$ than in the model or an additional phonon scattering of the $\Gamma$ electrons, for instance by the disorder-activated optical modes seen in Raman spectra \cite{Tanner2021}; the present data do not allow these possibilities to be distinguished. The model is therefore an upper bound, and the measured layers are still far from the alloy limit.

The Ge$_{0.92}$Sn$_{0.08}$ layers of the same work \cite{Tien2025} ($N_D\approx2\times10^{18}$~cm$^{-3}$; $\varepsilon_\parallel=-0.89$, $-0.25$ and $+0.25\,\%$, i.e.\ $E_L-E_\Gamma\approx-55$, $-3$ and $+37$~meV at 300~K) test the dependence on strain. The model reproduces the strong increase of $\mu_H$ under tensile strain, which is due to the $\Gamma$ electrons, but overestimates it by a factor of 4, as for the other layers (3200 against about 780~cm$^2$/Vs at 300~K); it gives nearly equal values for the compressive and the nearly relaxed layers (about 300~cm$^2$/Vs for both), whereas the measured ones differ by a factor of 2 (about 195 and 430~cm$^2$/Vs, read from Fig.~3a of Ref.~\cite{Tien2025}). The nearly relaxed layer lies at the $\Gamma$--L crossing, where intervalley alloy scattering dominates: its measured $\mu_H$ falls between the model values with and without this mechanism (300 and 1900~cm$^2$/Vs), which suggests that our normalization of the $\Gamma$--L alloy potential (Appendix~\ref{app:model}) may overestimate it by up to a factor of 2, the factor between the two readings of the density-of-states normalization discussed there. This uncertainty has little effect on the results for $x\ge0.10$, where $E_L-E_\Gamma>50$~meV in the relaxed alloy and few electrons are near the crossing. The Hall data of Tao \textit{et al.} \cite{Tao2020}, affected by parallel conduction in the substrate, and the polycrystalline layers of Ref.~\cite{Claflin2024} are not used.

\paragraph{Nonparabolicity.} The $\Gamma$ nonparabolicity can be tested on heavily doped layers, where the Fermi level lies high in the band. Shubnikov--de Haas oscillations measure the cyclotron mass of the $\Gamma$ electrons at the Fermi level and, through their frequency $f$, the Fermi wave vector $k_F=(2ef/\hbar)^{1/2}$ and the $\Gamma$-electron density $k_F^3/3\pi^2$ (spherical Fermi surface) \cite{Kaul2025}. Figure~\ref{fig:hall}(b) compares the measured masses with the Kane cyclotron mass $m_\Gamma(1+2\alpha_\Gamma E_F)$ of the model at 10~K. For $x=0.14$ ($\varepsilon_\parallel=-0.5\,\%$, $N_D\approx3\times10^{19}$~cm$^{-3}$) the measured $0.034\,m_0$ lies between the model value at the measured $k_F$ ($f=13.4$~T, $\Gamma$-electron density $2.8\times10^{17}$~cm$^{-3}$), $0.029\,m_0$, and the value at the Fermi level that the model gives for the nominal doping ($E_F=133$~meV above the $\Gamma$ edge), $0.036\,m_0$; the band-edge mass, $0.024\,m_0$, is 30\,\% below the measured value, so the nonparabolicity is needed to account for it. The model, however, puts four times more electrons in $\Gamma$ than the oscillation frequency indicates ($1.1\times10^{18}$ against $2.8\times10^{17}$~cm$^{-3}$), which suggests a lower active donor density or a smaller $E_L-E_\Gamma$ in this layer. For $x=0.12$ ($\varepsilon_\parallel=-0.44\,\%$) the measured $0.055\,m_0$ is 55--70\,\% above the model values (0.032--0.035\,$m_0$), a discrepancy that Kaul \textit{et al.} also find with their band structure \cite{Kaul2025}.

\begin{table}
\caption{Experimental data used for validation (electrons): Sn fraction $x$, in-plane strain $\varepsilon_\parallel$, electron density $n$ or phosphorus donor density $N_D$ in cm$^{-3}$, layer thickness $d$; mobilities in cm$^2$/Vs.}\label{tab:exp}
\begin{ruledtabular}
\begin{tabular}{p{1.6cm}p{2.6cm}p{3.5cm}}
\raggedright Ref. & \raggedright Sample & \raggedright Data\tabularnewline
\hline
\raggedright \cite{Tien2025} & \raggedright $x=0.129$, $\varepsilon_\parallel=-0.42\,\%$, $n\approx10^{18}$, $d=50$~nm & \raggedright $\mu_H$ 1500 (300 K), 6200 (50 K); $\sim T^{-1.4}$\tabularnewline
\raggedright \cite{SchulteBraucks2018} & \raggedright $x=0.125$, $\varepsilon_\parallel=-0.43\,\%$, $N_D=3$--$6\times10^{17}$ & \raggedright $\mu_H$ 4600 (50 K), 4458 (77 K); 600 (epi) and 1930 (GeSn on insulator) at 300 K\tabularnewline
\raggedright \cite{Kaul2025} & \raggedright $x=0.12$--$0.14$, $N_D=3\times10^{19}$ & \raggedright Shubnikov--de Haas: $m_\Gamma(E_F)$ 0.034--0.055; $\mu_\Gamma\approx2000$, $\mu_L\approx200$ (low $T$)\tabularnewline
\raggedright \cite{Kaul2026} & \raggedright $x=0.14$ films, $x=0.12$ wires & \raggedright quantum mobility of $\Gamma$ electrons, $\mu_q$ 3000--3500\tabularnewline
\raggedright \cite{Tao2020} & \raggedright $x=0.04$--0.14, $\varepsilon_\parallel<0$ & \raggedright $\mu_H$ 1007--1210 (300 K); parallel substrate\tabularnewline
\raggedright \cite{Claflin2024} & \raggedright polycrystalline, $x\approx0.057$ & \raggedright $\mu_H\sim$1200 (300 K), indicative\tabularnewline
\end{tabular}
\end{ruledtabular}
\end{table}

\section{Results}\label{sec:results}
\subsection{Energy relaxation in the $\Gamma$ valley}\label{sec:relax}
\paragraph{Definition of the relaxation times.} In the dilute limit and at zero field, the populations $P_i$ of thin energy shells of $\Gamma$ and L obey a master equation \cite{vanKampen2007} (described below),
\begin{equation}
\frac{dP_i}{dt}=\sum_j\left(W_{ji}P_j-W_{ij}P_i\right)\equiv(\mathsf{M}P)_i,
\label{eq:master}
\end{equation}
where $W_{ij}$ is the total scattering rate from shell $i$ to shell $j$, $P$ is the vector of the populations $P_i$, and $\mathsf{M}$ is the relaxation matrix, with elements $M_{ij}=W_{ji}-\delta_{ij}\sum_kW_{ik}$: the off-diagonal elements describe scattering into shell $i$, the diagonal ones scattering out of it. The relaxation modes are the eigenvectors of $\mathsf{M}$, $\mathsf{M}\phi_k=-\lambda_k\phi_k$, where $\lambda_0=0$ belongs to equilibrium and $0<\lambda_1\le\lambda_2\le\dots$. The longest relaxation time of a master equation is the inverse of its smallest nonzero eigenvalue \cite{vanKampen2007}. We take it as the energy relaxation time,
\begin{equation}
\tau_\varepsilon=1/\lambda_1 ,
\label{eq:taue}
\end{equation}
because it depends neither on the field nor on the initial perturbation; the more usual definitions, from the energy autocorrelation function and from the energy balance, are given below for comparison. In the SPM, whose one-step propagator has the eigenvalues $p_k$ ($p_0=1$), the same time is $\tau_\varepsilon=-\Delta t/\ln|p_1|$. The equilibrium autocorrelation function of the energy is a sum over the same modes \cite{Reggiani1985,KuhnReggianiVarani1992},
\begin{equation}
C_\varepsilon(t)=\langle\delta\varepsilon(t)\,\delta\varepsilon(0)\rangle=\sum_{k\ge1}w_k\,e^{-\lambda_kt},
\label{eq:ceps}
\end{equation}
where $w_k\ge0$ is the weight of mode $k$ in the initial fluctuation $\delta\varepsilon\,f_{\rm eq}$, and its integral time is
\begin{equation}
\tau_\varepsilon^{\rm int}=\frac{1}{C_\varepsilon(0)}\int_0^\infty C_\varepsilon(t)\,dt=\frac{\sum_kw_k/\lambda_k}{\sum_kw_k}.
\label{eq:tint}
\end{equation} At long times $C_\varepsilon$ decays with $\tau_\varepsilon$; the integral time is a weighted average over all modes, $\tau_\varepsilon^{\rm int}\le\tau_\varepsilon$, and the two coincide when one mode dominates. For Si, Ge, GaAs and In$_{0.53}$Ga$_{0.47}$As no mode is well separated and we use $\tau_\varepsilon^{\rm int}$. With e--e scattering the SPM operator depends on the solution and the correlation functions are not available (Appendix~\ref{app:num}); $\tau_\varepsilon$ is then obtained from the low-field energy balance \cite{Reggiani1985}, in which the power gained from the field equals the power given to the lattice,
\begin{equation}
evE=\frac{\langle\varepsilon\rangle-\langle\varepsilon\rangle_{\rm eq}}{\tau_\varepsilon^{\rm EB}},
\label{eq:teb}
\end{equation}
evaluated at 3--10~V/cm, where it does not depend on the field. $\tau_\varepsilon^{\rm EB}$ is an average over the modes excited by the field and need not coincide with Eq.~(\ref{eq:taue}) or (\ref{eq:tint}). In the dilute limit at $x=0.14$ it is $\approx0.8~\mu$s at 0.1--0.3~V/cm (less at higher fields, where the single-particle gas is no longer ohmic), against 442 and 345~ns from Eqs.~(\ref{eq:taue}) and (\ref{eq:tint}); with e--e scattering it is independent of the field over a decade (3.5--3.6~ns at $10^{12}$~cm$^{-3}$ between 1 and 10~V/cm, 46--48~ps at $10^{17}$~cm$^{-3}$ between 10 and 100~V/cm). With the same definition, the reduction of $\tau_\varepsilon$ by e--e scattering is therefore even larger. The order of magnitude is given by the estimate
\begin{equation}
\tau_\varepsilon^{\rm est}=\frac{k_BT}{m_\Gamma u^2}\,\tau_{ac},\qquad\frac{1}{\tau_{ac}}=\frac{\sqrt2\,D_{ac}^2\,m_\Gamma^{3/2}(k_BT)^{3/2}}{\pi\hbar^4\rho u^2},
\label{eq:test}
\end{equation}
with $m_\Gamma$ the band-edge effective mass of the $\Gamma$ valley, $D_{ac}$ its acoustic deformation potential, $\rho$ the mass density, $u$ the longitudinal sound velocity and $\tau_{ac}$ the elastic acoustic scattering time of $\Gamma$ electrons at $\varepsilon=k_BT$ (parabolic band) \cite{JacoboniReggiani1983}. The momentum relaxation time is the integral time of the velocity autocorrelation function $C_v(t)=\langle\delta v_x(t)\,\delta v_x(0)\rangle$, with $C_v(0)=\langle v_x^2\rangle$,
\begin{equation}
\tau_m=\frac{1}{C_v(0)}\int_0^\infty C_v(t)\,dt=\frac{D}{\langle v_x^2\rangle}=\frac{k_BT\,\mu}{e\,\langle v_x^2\rangle},
\label{eq:taum}
\end{equation}
where the last two forms follow from the Green--Kubo and Einstein relations \cite{Green1954,Kubo1957,Kogan1996}. The averages are taken at equilibrium; the last equality uses the Einstein relation and holds for a nondegenerate gas at zero field. Under field, $C_v(0)=\langle v_x^2\rangle-v_d^2$, with $v_d$ the drift velocity, and the Einstein relation is replaced by that of Price (Sec.~\ref{sec:noise}). At zero field the velocity, odd in $\mathbf k$, is not coupled to the populations, so the velocity autocorrelation function has no slow mode and decays in a fraction of a picosecond. For a single parabolic valley $\langle v_x^2\rangle=k_BT/m$ and $\tau_m=m\mu/e$; in \GeSn{} the L electrons and the nonparabolicity of $\Gamma$ lower $\langle v_x^2\rangle$, and at $x=0.14$ $\tau_m=0.37$~ps, against $m_\Gamma\mu/e=0.18$~ps. For \GeSn{} we evaluate Eq.~(\ref{eq:taum}) with the Rode mobility and $\langle v_x^2\rangle$ of the equilibrium distribution of the model; for Ge this reproduces the integral time computed with the SPM (0.289~ps) within 0.1\,\%.

\begin{figure*}[!t]
\includegraphics[width=\textwidth]{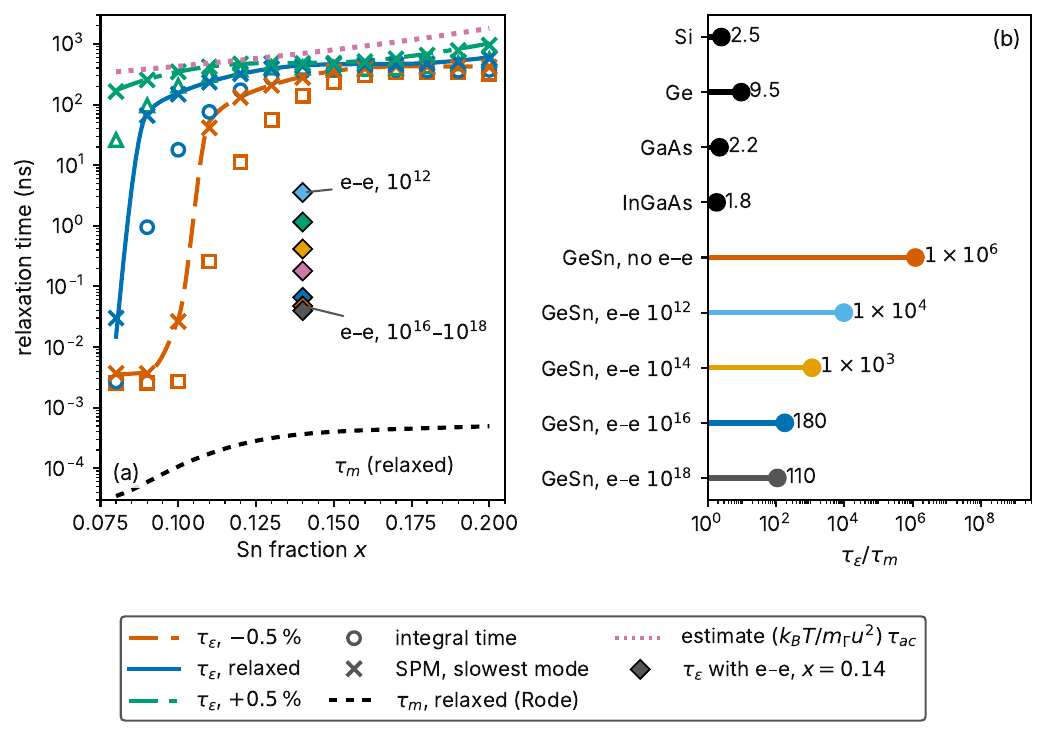}
\caption{(a) Energy relaxation time of the electron gas at zero field vs Sn fraction, 300~K, no impurities, relaxed (blue, solid) and for $\varepsilon_\parallel=-0.5\,\%$ (vermilion, dashed) and $+0.5\,\%$ (green, dash-dotted): dilute limit, slowest mode of the energy master equation (lines; mesh 0.05~meV), integral time of the energy autocorrelation function (open symbols) and slowest mode of the SPM ($240\times48$, crosses). Dotted: momentum relaxation time of the relaxed alloy, Eq.~(\ref{eq:taum}) with the Rode mobility (as in Table~\ref{tab:times}). Diamonds: $\tau_\varepsilon$ with e--e scattering at $x=0.14$ for $n=10^{12}$--$10^{18}$~cm$^{-3}$ (SPM energy balance at 10~V/cm). (b) Ratio $\tau_\varepsilon/\tau_m$ for Si, Ge, GaAs and In$_{0.53}$Ga$_{0.47}$As (SPM resolvent) and for Ge$_{0.86}$Sn$_{0.14}$ without and with e--e scattering: the ratio jumps from $\sim$1--10 to $\sim10^{6}$ in the single-particle model and falls to $\sim10^{2}$ with e--e at $n\ge10^{16}$~cm$^{-3}$. Pink dotted: estimate of Eq.~(\ref{eq:test}) ($D_{ac}=5$~eV); it ignores the $\Gamma$--L exchange and grows as $m_\Gamma^{-5/2}$, so it overestimates $\tau_\varepsilon$ at large $x$ (factor 1.6 at $x=0.14$). In (a), lines are monotone cubic interpolations through the computed points.}\label{fig:times}
\end{figure*}

Table~\ref{tab:times} compares the momentum and energy relaxation times of \GeSn{} with those of Si, Ge, GaAs and In$_{0.53}$Ga$_{0.47}$As computed with the same methods. In the common semiconductors $\tau_\varepsilon/\tau_m$ is between 2 and 10; in Ge$_{0.86}$Sn$_{0.14}$ in the dilute limit it is $\sim10^6$. Figure~\ref{fig:times}(a) shows how $\tau_\varepsilon$ builds up with $x$. Near the $\Gamma$--L crossing ($x\le0.08$ in the relaxed alloy) the $\Gamma$ electrons exchange energy with the lattice through L by intervalley phonons, and $\tau_\varepsilon$ is below 0.1~ns. As $E_L-E_\Gamma$ grows, the fraction of electrons that can reach L falls as $e^{-(E_L-E_\Gamma)/k_BT}$ and acoustic scattering in $\Gamma$ takes over: $\tau_\varepsilon$ rises to 154, 320 and 442~ns at $x=0.10$, 0.12 and 0.14 and stays at 0.45--0.6~$\mu$s above $x\approx0.15$, of the order of the estimate $\tau_\varepsilon\sim(k_BT/m_\Gamma u^2)\,\tau_{ac}$ [Eq.~(\ref{eq:test})], which ignores the $\Gamma$--L exchange and exceeds the computed value by a factor of 1.6 at $x=0.14$. Compressive strain lowers $E_L-E_\Gamma$ and shifts the curve to larger $x$ (288~ns at $x=0.14$ for $\varepsilon_\parallel=-0.5\,\%$), tensile strain to smaller $x$ (486~ns for $+0.5\,\%$). The slowest modes of the master equation and of the SPM agree within 3\,\%; the integral time of the energy autocorrelation function is shorter (345~ns at $x=0.14$, and by a factor of up to 10 at $x=0.10$), because faster, L-mediated modes carry part of the weight. With e--e scattering at $10^{16}$--$10^{18}$~cm$^{-3}$, $\tau_\varepsilon$ falls to 40--70~ps (Sec.~\ref{sec:ee}).

\paragraph{Numerical check of $\tau_\varepsilon$.}\label{sec:taue-master} Such a long time must be shown not to be a numerical artifact, because each acoustic collision exchanges less than about 1~meV. We therefore build the matrix $\mathsf{M}$ of Eq.~(\ref{eq:master}) from the same scattering rates as the other solvers, with the exact energy exchange $\hbar uq$ of each acoustic collision and the upward rates given by detailed balance. At $x=0.14$ it gives $\tau_\varepsilon=442$~ns, converged with the energy mesh within 1\,\%. The SPM gives 430--439~ns when the acoustic exchange is treated by a Fokker--Planck term; energy cells wider than $\hbar uq$ would instead make the relaxation artificially fast (Appendix~\ref{app:num}).

\begin{table}
\caption{Momentum and energy relaxation times at 300~K near equilibrium for the electron models used here, without impurities. Si, Ge, GaAs, InGaAs: integral relaxation times of the velocity ($\tau_m$) and energy ($\tau_\varepsilon$) autocorrelation functions at equilibrium, from the SPM resolvent ($240\times48$; Ge computed as \GeSn{} at $x=0$, identical to the Ge model of Ref.~\cite{Jacoboni1981} within 0.2\,\%). \GeSn{}: $\tau_m$ from Eq.~(\ref{eq:taum}) with the Rode mobility; $\tau_\varepsilon$ without e--e from the zero-field energy master equation (Sec.~\ref{sec:relax}) and with e--e ($n=10^{17}$~cm$^{-3}$) from the SPM energy balance at 10~V/cm, Eq.~(\ref{eq:teb}).}\label{tab:times}
\begin{ruledtabular}
\begin{tabular}{lccc}
Material & $\tau_m$ (ps) & $\tau_\varepsilon$ (ps) & $\tau_\varepsilon/\tau_m$\\
\hline
Si & 0.224 & 0.558 & 2.5\\
Ge & 0.289 & 2.74 & 9.5\\
GaAs & 0.333 & 0.735 & 2.2\\
In$_{0.53}$Ga$_{0.47}$As & 0.329 & 0.596 & 1.8\\
Ge$_{0.86}$Sn$_{0.14}$, no e--e & 0.37 & $4.4\times10^{5}$ & $1.2\times10^{6}$\\
Ge$_{0.86}$Sn$_{0.14}$, e--e, $10^{17}$ & 0.37 & $\approx50$ & $\approx1.3\times10^{2}$\\
\end{tabular}
\end{ruledtabular}
\end{table}

\subsection{End of the ohmic regime}
\begin{figure*}[!t]
\includegraphics[width=\textwidth]{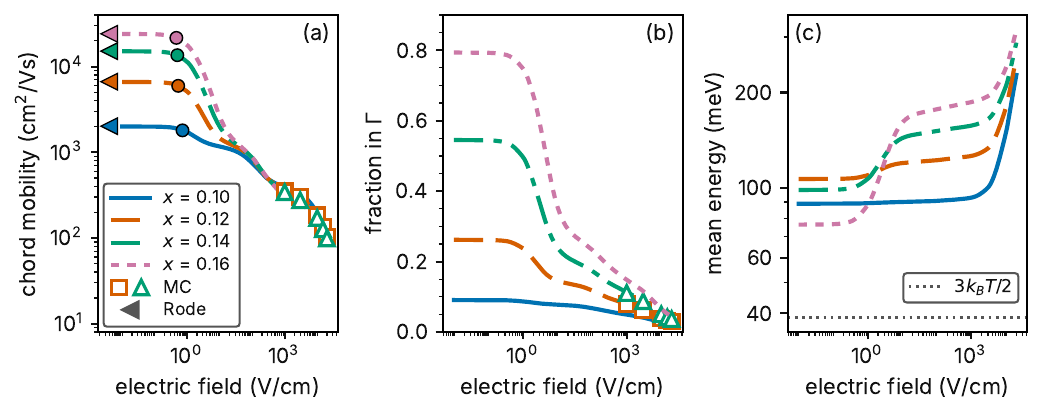}
\caption{SPM steady states of relaxed \GeSn{} at 300~K for $x=0.10$ (blue, solid), 0.12 (vermilion, dashed), 0.14 (green, dash-dotted) and 0.16 (pink, dotted) (lines; grid $240\times48$, $\Delta t=0.2$~fs, no impurities) and MC (open symbols in the same colors, 1--20~kV/cm, $x=0.12$ and 0.14); fields are limited to 20~kV/cm (Sec.~\ref{sec:methods}): (a) chord mobility $v/E$, with the Rode zero-field mobility (triangles) and the critical field $E_c$ (filled circles, $v/E=0.9\mu_0$); (b) fraction of electrons in $\Gamma$; (c) mean energy (from the $\Gamma$ edge, including the valley offset); dotted: $3k_BT/2$. At low field the mean energy equals the Maxwell--Boltzmann equilibrium value of the model (89, 107, 98 and 76~meV), which exceeds $3k_BT/2$ mainly because each L electron carries the offset $E_L-E_\Gamma$ (32--66~meV on average) and, by 1--5~meV, because of the nonparabolicity. Lines are monotone cubic interpolations through the computed points.}\label{fig:muE}
\end{figure*}

Figure~\ref{fig:muE}(a) shows the chord mobility $v/E$ of the relaxed alloy from 0.01~V/cm to 20~kV/cm. At the lowest field the SPM reproduces the Rode mobility within 1\,\% (15\,094 against 15\,155~cm$^2$/Vs at $x=0.14$). We define the critical field $E_c$, which marks the end of the ohmic regime, as the field at which the chord mobility has fallen by 10\,\% from its zero-field value $\mu_0$. It is very low: $E_c=0.72$, 0.53, 0.50 and 0.47~V/cm for $x=0.10$, 0.12, 0.14 and 0.16. At $x=0.14$, $v/E$ is 11\,400, 5600 and 2000~cm$^2$/Vs at 1, 3 and 10~V/cm. In GaAs the corresponding field is of the order of 1~kV/cm. The energy-balance estimate $E_c^{\rm est}\simeq[3k_BT/(2e\mu_0\tau_\varepsilon)]^{1/2}$, the field at which the power gained from the field heats the gas by $3k_BT/2$, gives 2.4~V/cm at $x=0.14$, five times the computed $E_c$, because a 10\,\% drop of $v/E$ requires a heating much smaller than $3k_BT/2$. The estimate also misses the weak dependence on $x$: $\mu_0\tau_\varepsilon$ changes by a factor of 20 between $x=0.10$ and 0.16, so $E_c^{\rm est}$ changes by 4.5, whereas $E_c$ changes by 1.5. At $x=0.10$ most electrons are in L, and the mobility falls when the minority $\Gamma$ electrons, which carry most of the current, heat and transfer to L.

The heating appears in the populations and in the mean energy [Fig.~\ref{fig:muE}(b),(c)]: at $x=0.14$ the fraction of electrons in $\Gamma$ falls from 0.545 at equilibrium to 0.50, 0.37 and 0.24 at 1, 3 and 10~V/cm, and the mean energy rises from 98 to 107, 126 and 144~meV. The mean energy therefore rises in two steps [Fig.~\ref{fig:muE}(c)]. Up to $\sim$10~V/cm it rises mainly because the hot $\Gamma$ electrons transfer to L, each carrying the offset $E_L-E_\Gamma$. Between $\sim$30~V/cm and 1~kV/cm, with most electrons in L, both quantities change slowly: in L the energy relaxes in picoseconds through optical and intervalley phonons, and the power $e\mu E^2$ gained by the heavy L electrons is still small. Above $\sim$3~kV/cm the L electrons themselves heat, and the mean energy rises from 164 to 288~meV at 20~kV/cm. Between 1 and 20~kV/cm, where MC results are available, the SPM and the MC agree within 2\,\% on the drift velocity, and their $\Gamma$ fractions differ by less than 0.003 in absolute value (Appendix~\ref{app:num}).

\subsection{Distribution function}
\begin{figure*}[!t]
\includegraphics[width=0.97\textwidth]{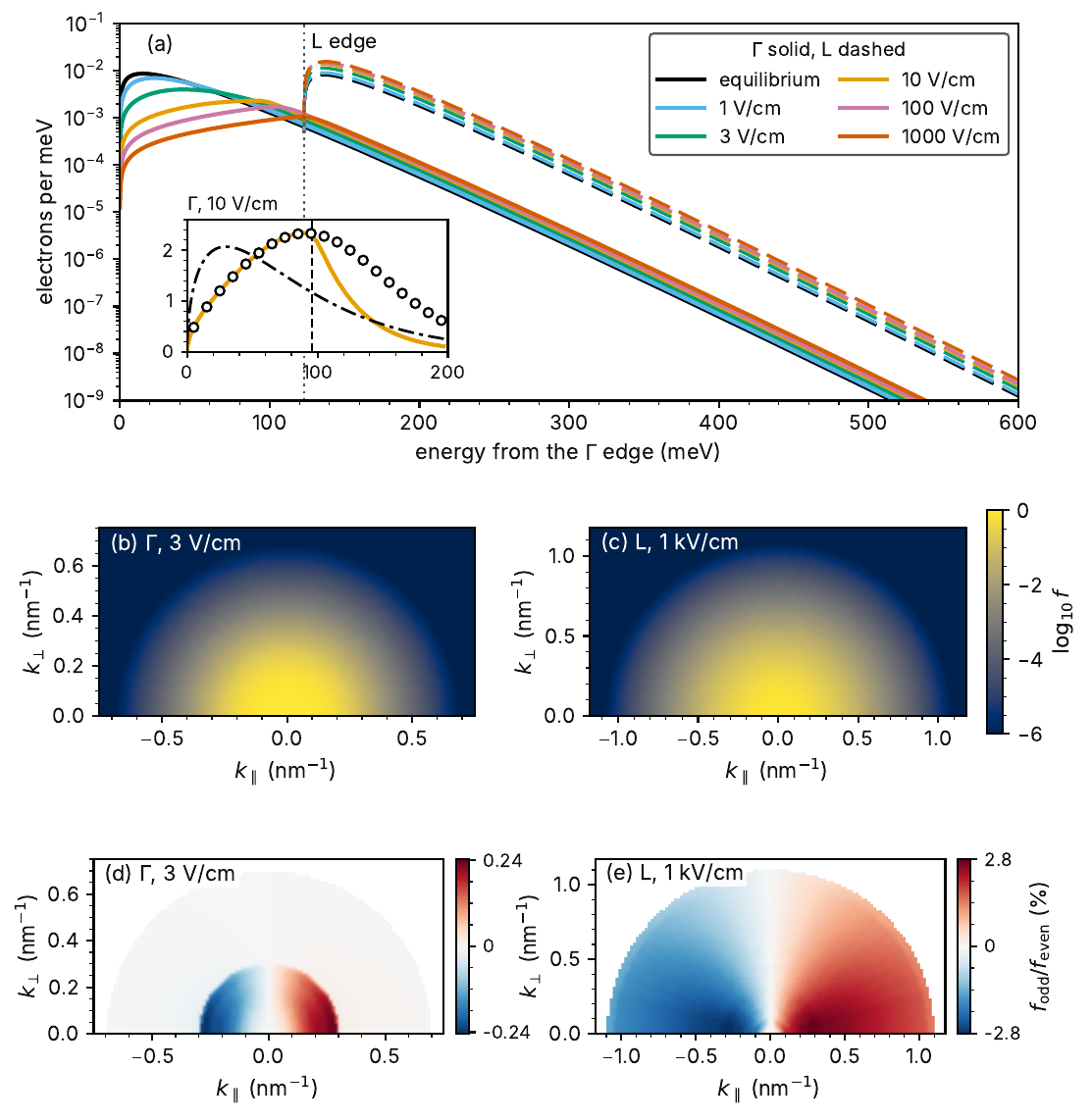}
\caption{SPM distribution functions for $x=0.14$ (relaxed, 300~K). (a) Energy distribution of $\Gamma$ (solid) and L (dashed) electrons at equilibrium and at 1, 3, 10, 100 and 1000~V/cm, energies from the $\Gamma$ edge; dotted: L edge. (b) $\log_{10}f(k_\parallel,k_\perp)$ in the $\Gamma$ valley at 3~V/cm and (c) in the L valley at 1~kV/cm (the force on the electrons points along $+k_\parallel$). (d),(e) Ratio of the odd to the even part of $f$, $[f(k_\parallel,k_\perp)-f(-k_\parallel,k_\perp)]/[f(k_\parallel,k_\perp)+f(-k_\parallel,k_\perp)]$, for (b) and (c), in percent, each panel with its own color scale; white: $f$ below $10^{-6}$ of its maximum, not shown (the outer edges of the colored regions are this cut, not a physical feature); a $3\times3$ median filter removes isolated mesh points, on a few rings of constant $|k|$, where the mapping onto the Cartesian $k$ mesh breaks the mirror symmetry. Inset: $\Gamma$ electrons at 10~V/cm on a linear scale ($10^{-3}$ electrons per meV vs energy in meV): SPM (line), Davydov form, Eq.~(\ref{eq:davydov}) (circles), and Maxwellian at $T_e=515$~K with the same mean energy and population (dash-dotted); dashed: absorption threshold $E_L-E_\Gamma-\hbar\omega_{\Gamma L}$ (96~meV), below which the Davydov form is normalized. Each point of $\log f$ is replaced by the weighted average $(y_{i-1}+2y_i+y_{i+1})/4$ of three neighbouring energy cells, which removes a cell-to-cell (odd--even) ripple of the SPM distributions (amplitude below 8\,\%) and leaves the smooth variation unchanged.}\label{fig:dist}
\end{figure*}

Figure~\ref{fig:dist}(a) shows the SPM energy distributions at $x=0.14$. Already at 1--3~V/cm the $\Gamma$ distribution is strongly distorted: the low-energy states empty and the electrons pile up below the threshold $E_L-E_\Gamma-\hbar\omega_{\Gamma L}=96$~meV, above which they are removed by $\Gamma\to$L scattering. Below the threshold the $\Gamma$ distribution follows within a few percent (inset) the Davydov form for quasi-elastic acoustic losses \cite{Davydov1936}, computed with the same rates,
\begin{equation}
\frac{d\ln f_0}{d\varepsilon}=-\left\{k_BT\left[1+\frac{(eE)^2\tau_m\tau_{ac}}{3m_\Gamma^2(1+2\alpha_\Gamma\varepsilon)^2u^2}\right]\right\}^{-1},
\label{eq:davydov}
\end{equation}
the diffusion-approximation solution with $\tau_m$ from acoustic and alloy scattering and $\tau_{ac}$ from acoustic scattering alone, normalized below the threshold. A Maxwellian with the same mean energy ($T_e=515$~K at 10~V/cm) is wrong by more than a factor of 2: the $\Gamma$ gas cannot be described by an electron temperature. In $k$ space the distribution remains nearly isotropic [Fig.~\ref{fig:dist}(b)--(e)], because the elastic alloy scattering randomizes the momentum much faster than the energy relaxes; at 3~V/cm the drift velocity, 166~m/s, is more than three orders of magnitude below the thermal velocity of $\Gamma$ electrons (about $8\times10^5$~m/s). To quantify the anisotropy we split $f$ into an even part, $f_{\rm even}=[f(k_\parallel,k_\perp)+f(-k_\parallel,k_\perp)]/2$, which is unchanged when the component of $\mathbf k$ along the force is reversed, and an odd part, $f_{\rm odd}=[f(k_\parallel,k_\perp)-f(-k_\parallel,k_\perp)]/2$, which changes sign. The even part fixes the energy distribution and the valley populations, but carries no current; the drift velocity is the average of $v_\parallel$ over $f_{\rm odd}$ alone. The ratio $f_{\rm odd}/f_{\rm even}$ measures, at each $\mathbf k$, the relative excess of electrons moving along the force over those moving against it. Its physical meaning follows from the first-order (diffusion) solution of the Boltzmann equation \cite{JacoboniReggiani1983}, $f_{\rm odd}/f_{\rm even}=eEv\tau_m|d\ln f_{\rm even}/d\varepsilon|\cos\theta$: between two collisions an electron travels a mean free path $\ell=v\tau_m$ and gains from the field at most the energy $eE\ell$, and the ratio compares this energy with the energy over which $f_{\rm even}$ changes appreciably ($k_BT$ for a Maxwellian). A small ratio means that each free flight moves the electron only slightly within the distribution, so that the collisions keep $f$ nearly isotropic and the field is a small perturbation for each electron, even when, as here, the energy distribution as a whole is far from equilibrium. In $\Gamma$ at 3~V/cm, with the thermal velocity and $\tau_m=0.37$~ps, $\ell\approx0.3~\mu$m and $eE\ell\approx0.1$~meV, of the order of $10^{-3}k_BT$. The ratio is shown in Fig.~\ref{fig:dist}(d),(e): it is at most 0.24\,\% in $\Gamma$ at 3~V/cm and 2.8\,\% in L at 1~kV/cm, which justifies the reduction to the energy distribution. In $\Gamma$ the anisotropy vanishes above the absorption threshold $E_L-E_\Gamma-\hbar\omega_{\Gamma L}$ ($k\approx0.26$~nm$^{-1}$): there the transfer to L randomizes the momentum before the field can orient it, so that the current is carried by the electrons below the threshold. The same threshold cuts the energy distribution in the inset of Fig.~\ref{fig:dist}(a). In L the anisotropy extends over all energies and decreases slowly with $k$, from 2.8\,\% at 0.3~nm$^{-1}$ to 1.6\,\% at 1~nm$^{-1}$; since the L distribution is exponential at 1~kV/cm [Fig.~\ref{fig:dist}(a)], $v\tau_m$ is nearly constant, i.e.\ the scattering rate grows with energy like the density of states, as the alloy and intervalley rates do.

\subsection{Diffusion and noise}\label{sec:noise}
\begin{figure}
\includegraphics[width=\columnwidth]{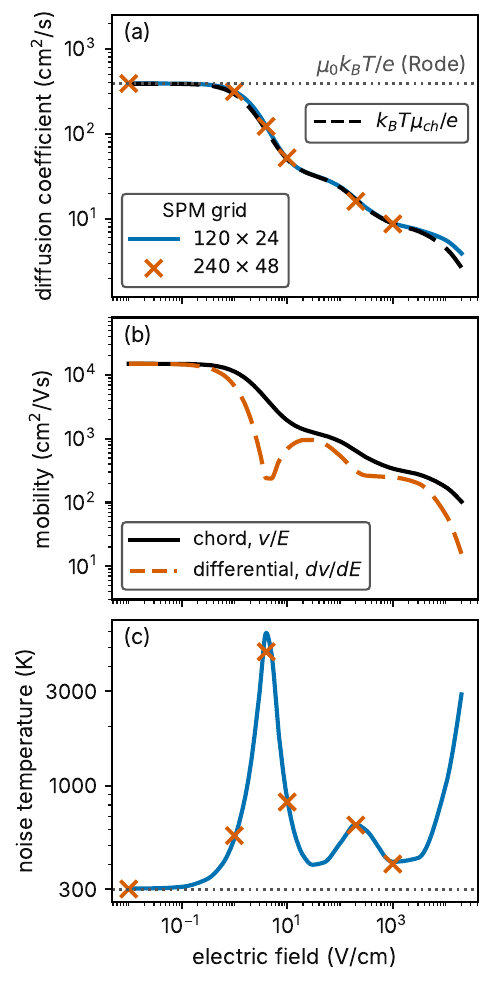}
\caption{(a) Longitudinal diffusion coefficient (Green--Kubo, SPM resolvent), (b) chord mobility $v/E$ (solid) and differential mobility $\mu_d=dv/dE$ (dashed) from the SPM drift velocity on the $120\times24$ grid, and (c) noise temperature $T_n=eD/(k_B\mu_d)$ vs field for relaxed Ge$_{0.86}$Sn$_{0.14}$ at 300~K, dilute limit (no e--e), no impurities; SPM on a grid of $N_k\times N_\mu=120\times24$ (line) and $240\times48$ (crosses) cells per valley in $\mathbf k$ space ($N_k$ shells in $k$, $N_\mu$ cells in $\cos\theta$; Appendix~\ref{app:num}). Dotted: $\mu_0k_BT/e$ with the Rode mobility and $T_n=300$~K. Dashed: $k_BT\mu_{ch}/e$, the Einstein relation with the chord mobility $\mu_{ch}=v/E$ of the same SPM calculations. All lines are monotone cubic interpolations through the 24 fields computed on the $120\times24$ grid (3--4 per decade, 0.01~V/cm to 20~kV/cm); $\mu_d$ is obtained at these fields from the numerical derivative of $\ln v$ with respect to $\ln E$.}\label{fig:noise}
\end{figure}

Figure~\ref{fig:noise} shows the longitudinal diffusion coefficient $D=\int_0^\infty C_v(t)\,dt$, with $C_v$ the velocity autocorrelation function of Eq.~(\ref{eq:taum}), computed with the SPM resolvent, and the noise temperature $T_n=eD/(k_B\mu_d)$, with $\mu_d=dv/dE$ the differential mobility, for relaxed Ge$_{0.86}$Sn$_{0.14}$ in the dilute limit. At 0.01~V/cm $D=391$~cm$^2$/s and $T_n=302$~K, within 1\,\% of the Einstein relation with the Rode mobility. Out of equilibrium the Einstein relation is replaced by the fluctuation--diffusion relation of Price \cite{Price1960,Price1965}: for homogeneous fluctuations without generation--recombination, the low-frequency spectral density of the current fluctuations of a sample of length $L$ and cross section $A$ is $S_I(0)=4e^2nAD/L$ at any field. With the generalized Nyquist formula $S_I(\omega)=4k_BT_n(\omega)\,\mathrm{Re}\,G(\omega)$, where $G$ is the small-signal conductance and $G(0)=en\mu_dA/L$, this gives $D/\mu_d=k_BT_n/e$: the differential mobility replaces the chord mobility and $T_n$ replaces the lattice temperature, to which it reduces at equilibrium; its excess over the lattice temperature measures the deviation from equilibrium.

$D$ follows the chord mobility $\mu_{ch}=v/E$ closely [dashed line in Fig.~\ref{fig:noise}(a)]: $eD/(k_B\mu_{ch})$ stays between 300 and 343~K from 0.01~V/cm up to 3~kV/cm and rises only above (440~K at 20~kV/cm), when the L electrons heat up. The structure of $D$ is therefore that of $\mu_{ch}$, i.e.\ of the $\Gamma$ population: a plateau ($D=391$~cm$^2$/s, $\Gamma$ fraction 0.545) up to $\sim$0.3~V/cm, a steep fall from 316 to 51~cm$^2$/s between 1 and 10~V/cm, where the $\Gamma$ fraction drops from 0.50 to 0.24, a shoulder at 15--50~V/cm (41--30~cm$^2$/s, fraction 0.22--0.19), a second fall to 9~cm$^2$/s at 1~kV/cm (fraction 0.11), and a slow decrease when nearly all electrons are in L. That $eD/(k_B\mu_{ch})$ remains close to the lattice temperature even in the bottleneck regime, where the $\Gamma$ electrons are hot, means that the loss of mobility by transfer outweighs the heating.

The noise temperature, instead, involves the differential mobility $\mu_d$ and peaks where $v$ grows sublinearly and $\mu_d\ll\mu_{ch}$ [Fig.~\ref{fig:noise}(b)]: at 4~V/cm $\mu_d$ is about 6\,\% of $\mu_{ch}$. It rises to a sharp maximum of about $5\times10^3$~K at 4~V/cm (20\,\% higher on the $120\times24$ grid: near the peak $\mu_d$ is small and sensitive to the discretization). $T_n$ is not an electron temperature. The $\Gamma$ distribution is not Maxwellian [Fig.~\ref{fig:dist}(a)], and a temperature defined from the mean kinetic energy of the $\Gamma$ electrons stays below 520~K up to 10~V/cm (410~K at 3~V/cm): the maximum of $T_n$ comes from the small $\mu_d$, not from the heating. There the $\Gamma$ electrons are already hot but the transfer to L has not yet begun in earnest, and the drift velocity has an almost flat plateau (166, 170 and 171~m/s at 3, 4 and 5~V/cm), so that $\mu_d$ is small while $D$ is still large. Above $\sim$10~V/cm the transfer to L restores a finite $\mu_d$ and $T_n$ falls to about 400~K. A second, weaker maximum ($\approx640$~K at 200~V/cm) is the tail of the same transfer: between 50 and 1000~V/cm the mean energy hardly changes (149--157~meV), but the $\Gamma$ fraction still falls from 0.19 to 0.11, and each transferred electron passes from the mobile $\Gamma$ valley to the heavy L valleys, so that $v$ grows sublinearly ($d\ln v/d\ln E\approx0.5$ at 100--300~V/cm) and $\mu_d$ is about half the chord mobility. Above 1~kV/cm the transfer slows down, $v$ becomes nearly linear and $T_n$ returns to about 410~K; it rises again above 3~kV/cm with the heating of the L electrons (mean energy 164 to 288~meV between 3 and 20~kV/cm). The maximum of $T_n$ is a direct signature of the acoustic bottleneck: with e--e scattering the ohmic regime extends to 60--120~V/cm (Sec.~\ref{sec:ee}), so this maximum should move to correspondingly higher fields; $D$ and $T_n$ were not computed with e--e scattering (Appendix~\ref{app:num}).

\subsection{Electron--electron scattering: a bridge from $\Gamma$ to the lattice}\label{sec:ee}
\begin{figure*}[!t]
\includegraphics[width=\textwidth]{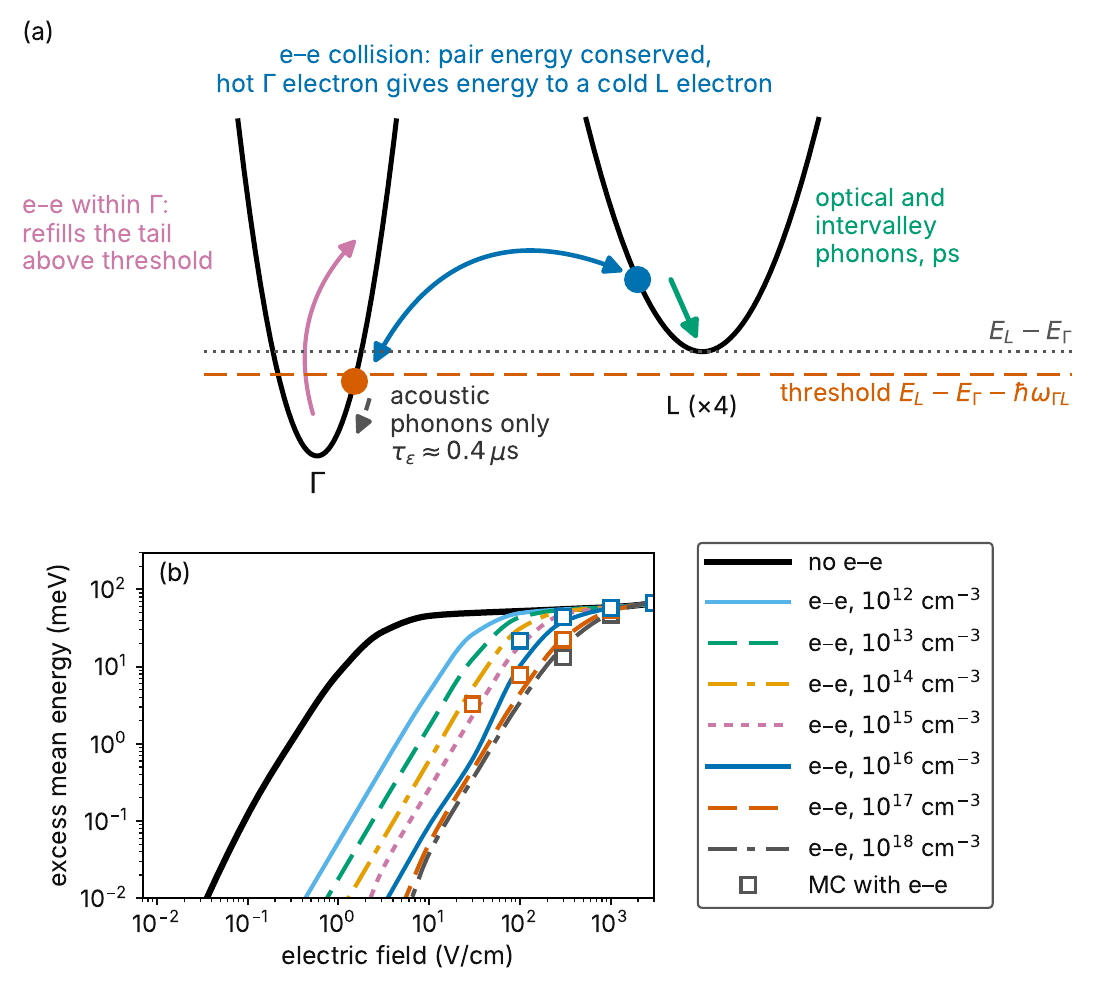}
\caption{(a) Energy relaxation of $\Gamma$ electrons in direct-gap \GeSn{} (scheme, $x=0.14$, energies to scale). Below the threshold $E_L-E_\Gamma-\hbar\omega_{\Gamma L}$ (dashed) phonons relax the energy of $\Gamma$ electrons only through acoustic scattering ($\tau_\varepsilon\approx0.4~\mu$s). e--e collisions conserve the energy of the pair but let a hot $\Gamma$ electron give energy to an L electron, which relaxes it through optical and intervalley phonons in picoseconds, and refill the tail of $\Gamma$ above the threshold. (b) Excess mean energy $\langle\varepsilon\rangle-\langle\varepsilon\rangle_{\rm eq}$ vs field without e--e (black) and with e--e for $n=10^{12}$--$10^{18}$~cm$^{-3}$ (SPM $120\times24$, lines; MC with e--e at $10^{16}$, $10^{17}$ and $10^{18}$~cm$^{-3}$, squares in the color of the density; MC points with excess energy below 1~meV, within their statistical uncertainty, are omitted); relaxed, 300~K, no impurities, Boltzmann statistics. In (b), lines are monotone cubic interpolations through the computed points.}\label{fig:eemech}
\end{figure*}

The single-particle results above describe the dilute limit. Figure~\ref{fig:eemech}(a) sketches how e--e scattering changes them. A collision conserves the energy of the pair, so it cannot by itself give energy to the lattice; it acts in two other ways. (i) It transfers energy between populations: a hot $\Gamma$ electron gives energy to an L electron, and the L electrons, heavy and four-fold degenerate, pass it to the lattice through optical and intervalley phonons in picoseconds. The energy of $\Gamma$ thus relaxes through the bridge $\Gamma\xrightarrow{\text{e--e}}\text{L}\xrightarrow{\text{phonons}}$ lattice, whose rate grows with the density of L electrons. (ii) It redistributes the energy within $\Gamma$, towards a Maxwellian at an electron temperature, and refills the tail above the threshold $E_L-E_\Gamma-\hbar\omega_{\Gamma L}$, where the $\Gamma\to$L phonon channel opens. In the dilute limit both channels vanish and the acoustic $\tau_\varepsilon$ is recovered.

Figure~\ref{fig:eemech}(b) shows the result at $x=0.14$: the excess mean energy at 1~V/cm, 8.2~meV without e--e, becomes 0.053, 0.018, 0.006 and 0.001~meV at $n=10^{12}$, $10^{13}$, $10^{14}$ and $10^{15}$~cm$^{-3}$, and less than $10^{-3}$~meV at $10^{16}$--$10^{18}$~cm$^{-3}$; correspondingly the fraction of electrons in $\Gamma$ at 1~V/cm is 0.497 without e--e and stays at its equilibrium value, 0.545, at all densities with e--e. The bridge works even at very low density because the acoustic channel it competes with is so weak: the classical rate of energy exchange between two electron populations (energy equipartition) \cite{Spitzer1962}, $\nu_{ee}=(8\sqrt{2\pi}/3)\,ne^4\ln\Lambda/[(4\pi\epsilon_s)^2m^{1/2}(2k_BT)^{3/2}]$, where $\ln\Lambda\approx10$ is the Coulomb logarithm ($\Lambda$ is the ratio of the screening length to the minimum impact parameter), is about $10^{8}$~s$^{-1}$ at $10^{12}$~cm$^{-3}$ for $m=m_\Gamma$, against $1/\tau_\varepsilon\approx2\times10^{6}$~s$^{-1}$ for the acoustic phonons, and of the order of the rate $1/\tau_\varepsilon\approx3\times10^8$~s$^{-1}$ found with e--e at this density. At low field the excess energy grows as $E^2$ (0.005, 0.053 and 0.48~meV at 0.3, 1 and 3~V/cm for $10^{12}$~cm$^{-3}$), as expected in the warm-electron regime, and the energy balance $\tau_\varepsilon=\Delta\langle\varepsilon\rangle/(evE)$ gives, at 3--10~V/cm, $\tau_\varepsilon\approx3.5$, 1.2, 0.41 and 0.18~ns at $n=10^{12}$--$10^{15}$~cm$^{-3}$, against 0.44~$\mu$s without e--e. At $10^{16}$--$10^{18}$~cm$^{-3}$ it saturates at about 50~ps (40--70~ps), because the bottleneck is then the energy loss of the L electrons and the $\Gamma$--L exchange itself. An independent check with the many-body ensemble MC, in which electrons heated at 1~kV/cm relax at zero field, gives a decay time of the mean energy of 55--60~ps at $10^{17}$~cm$^{-3}$ and about 40~ps at $10^{18}$~cm$^{-3}$, the same with and without Pauli blocking within the statistical error, against 47 and 40~ps from the SPM energy balance (Appendix~\ref{app:num}, Fig.~\ref{fig:eerelax}). The two definitions differ (decay of a large excess energy against linear response), and their agreement within about 20\,\% confirms the reduction of $\tau_\varepsilon$ by four orders of magnitude. At $10^{17}$~cm$^{-3}$ the gas is still nondegenerate (Sec.~\ref{sec:fd}). The separation of the two relaxation times shrinks from $\sim10^6$ to about $10^2$ (Table~\ref{tab:times}), still much larger than in the common semiconductors.

\begin{figure*}[!t]
\includegraphics[width=\textwidth]{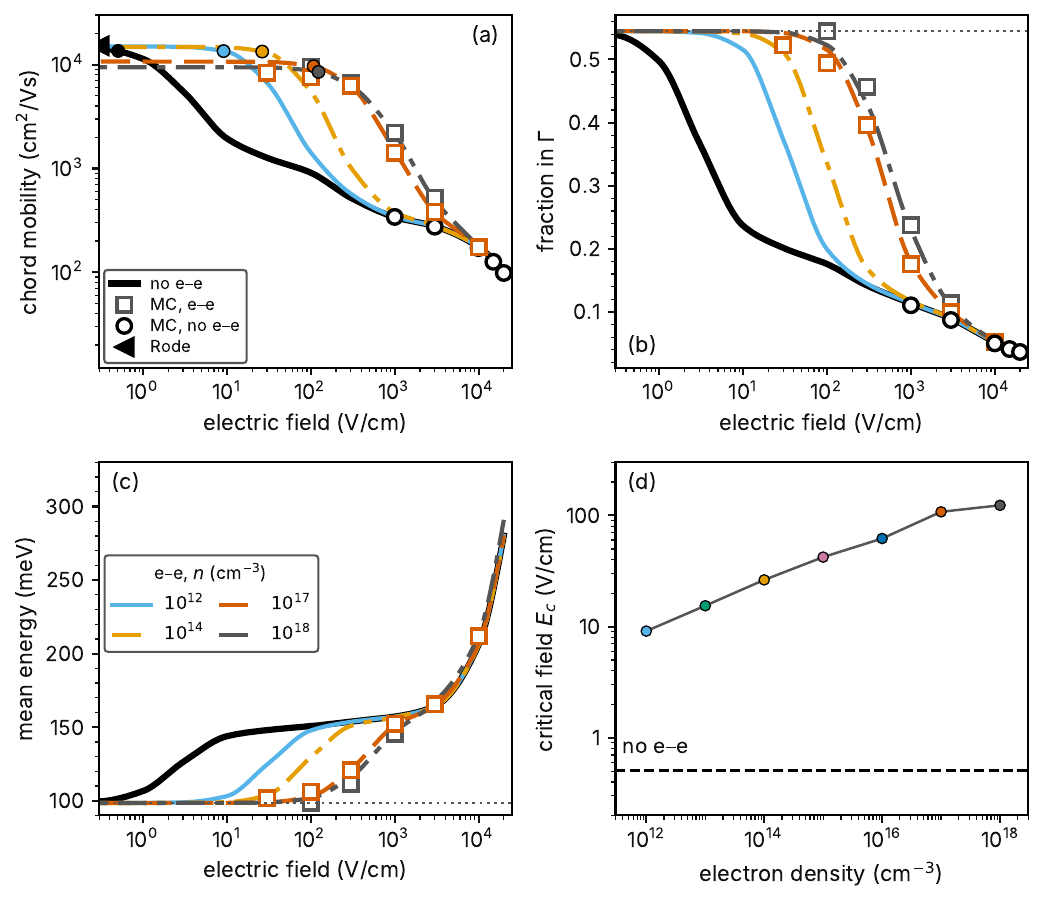}
\caption{Steady states of relaxed Ge$_{0.86}$Sn$_{0.14}$ at 300~K, without impurities, with and without e--e scattering: (a) chord mobility $v/E$ (triangle: Rode, Boltzmann; filled circles: critical field $E_c$, where $v/E$ is 10\,\% below its low-field value), (b) fraction of electrons in $\Gamma$ (dotted: equilibrium), (c) mean energy (dotted: equilibrium), (d) critical field vs electron density with e--e scattering (dashed: single-particle model). Black: single-particle model, Boltzmann statistics (SPM, $120\times24$; open circles: MC). Colored lines: SPM with e--e for $n=10^{12}$, $10^{14}$, $10^{17}$ and $10^{18}$~cm$^{-3}$ [all densities from $10^{12}$ to $10^{18}$~cm$^{-3}$ in (d)]; squares: MC with e--e at $10^{17}$ and $10^{18}$~cm$^{-3}$ (color of the density). Lines are monotone cubic interpolations through the computed points.}\label{fig:muEee}
\end{figure*}

\begin{figure*}[!t]
\includegraphics[width=\textwidth]{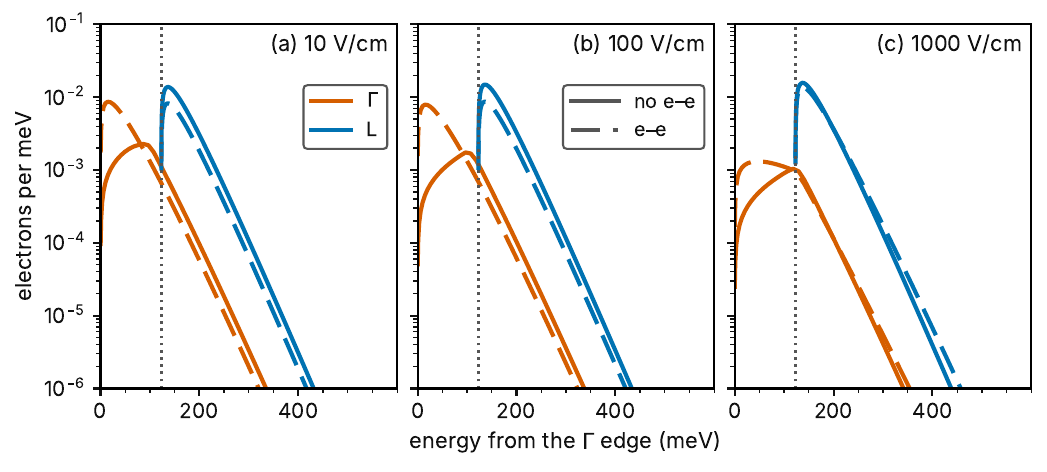}
\caption{SPM energy distributions of $\Gamma$ (vermilion) and L (blue) electrons in Ge$_{0.86}$Sn$_{0.14}$ at (a) 10, (b) 100 and (c) 1000~V/cm without e--e (solid) and with e--e at $10^{17}$~cm$^{-3}$ (dashed); energies from the $\Gamma$ edge, dotted: L edge. Each point of $\log f$ is replaced by the weighted average $(y_{i-1}+2y_i+y_{i+1})/4$ of three neighbouring energy cells, which removes a cell-to-cell (odd--even) ripple of the SPM distributions (amplitude below 8\,\%) and leaves the smooth variation unchanged.}\label{fig:distee}
\end{figure*}

The consequences for transport are shown in Fig.~\ref{fig:muEee}. With e--e scattering the chord mobility at 1~V/cm becomes 13\,200, 10\,700 and 9400~cm$^2$/Vs at $n=10^{16}$, $10^{17}$ and $10^{18}$~cm$^{-3}$, against 11\,300 in the dilute limit (same grid). It is below the zero-field value of the single-particle SPM on the same grid (15\,033~cm$^2$/Vs at 0.01~V/cm; Rode 15\,155~cm$^2$/Vs) by 12, 29 and 37\,\%, because the $\Gamma$--L collisions also exchange momentum, dragging the light $\Gamma$ electrons by the heavy L ones. The ohmic regime ($v/E$ within 10\,\% of its low-field value) ends at about 0.5~V/cm without e--e and [Fig.~\ref{fig:muEee}(d)] at about 9, 15, 26, 42, 62, 110 and 120~V/cm for $n=10^{12}$, $10^{13}$, \dots, $10^{18}$~cm$^{-3}$. These values are computed with Boltzmann statistics; above $\sim10^{17}$~cm$^{-3}$ degeneracy also matters (Sec.~\ref{sec:fd}). Above 30~V/cm the MC with e--e agrees with the SPM within the MC uncertainty and the grid dependence of the SPM (Appendix~\ref{app:num}); below, the MC drift velocity is lost in the thermal noise (20\,\% at 30~V/cm with $10^9$ flights), and the SPM is a much more practical tool. Above about 1~kV/cm the transfer to L is driven by the field and all densities converge to the single-particle curve. Between the two regimes the transfer is abrupt: with e--e scattering the $\Gamma$ electrons remain close to equilibrium up to a few tens of V/cm and then move to the heavy L valleys over a narrow range of fields. The distribution functions (Fig.~\ref{fig:distee}) show the same effect: at 10~V/cm the $\Gamma$ distribution with e--e is close to the equilibrium one, while without e--e it is flat up to the L edge.

\subsection{Degeneracy}\label{sec:fd}
\begin{figure*}[!t]
\includegraphics[width=\textwidth]{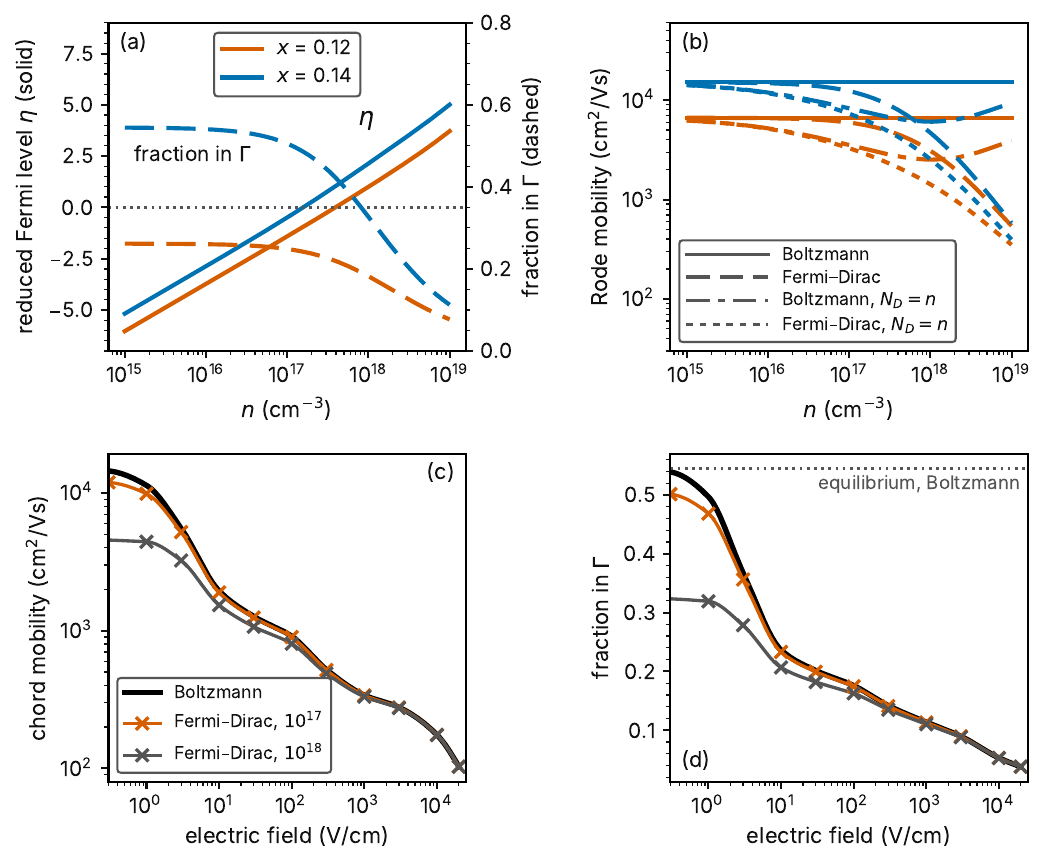}
\caption{(a) Reduced Fermi level $\eta=(E_F-E_\Gamma)/k_BT$ (solid, left axis) and fraction of the electrons in $\Gamma$ (dashed, right axis) vs electron density for relaxed \GeSn{} at 300~K, $x=0.12$ (vermilion) and 0.14 (blue), Fermi--Dirac statistics, no impurities. (b) Rode mobility vs electron density: Boltzmann (solid) and Fermi--Dirac (dashed) statistics without impurities, and with ionized donors $N_D=n$ (dash-dotted: Boltzmann, dotted: Fermi--Dirac). (c) Chord mobility and (d) fraction of electrons in $\Gamma$ vs electric field at $x=0.14$, SPM without e--e and without impurities: Boltzmann statistics (black) and Fermi--Dirac statistics at $10^{17}$ (vermilion) and $10^{18}$~cm$^{-3}$ (grey, crosses at the computed fields); dotted in (d): equilibrium with Boltzmann statistics. Lines are monotone cubic interpolations through the computed points.}\label{fig:rodefd}
\end{figure*}

The small $\Gamma$ mass makes the electron gas degenerate at moderate densities: at $x=0.14$ the reduced Fermi level $\eta=(E_F-E_\Gamma)/k_BT$ crosses zero at $1.6\times10^{17}$~cm$^{-3}$ and reaches 2.1 at $10^{18}$~cm$^{-3}$ [Fig.~\ref{fig:rodefd}(a)]. The Pauli principle fills the few $\Gamma$ states and pushes electrons into the L valleys, whose mobility is low: without impurities, the Rode mobility falls from 15\,200 (Boltzmann) to 12\,300 at $10^{17}$ and 4700~cm$^2$/Vs at $10^{18}$~cm$^{-3}$; with ionized donors $N_D=n$ the values are 7300 and 2500~cm$^2$/Vs (8300 and 6100 with Boltzmann statistics) [Fig.~\ref{fig:rodefd}(b)]. Fermi--Dirac statistics is therefore needed for any comparison with samples doped above about $10^{17}$~cm$^{-3}$ (see also the analytical mobility model of Ref.~\cite{Mukhopadhyay2026}, which includes degeneracy and e--e scattering), where $\eta$ approaches zero (Fig.~\ref{fig:hall} already uses it); at $10^{16}$~cm$^{-3}$ ($\eta\approx-3$) the Fermi--Dirac and Boltzmann mobilities differ by about 2\,\%, and Boltzmann statistics is adequate. Degeneracy also weakens the bottleneck. With Pauli blocking in the SPM and without e--e, the drop of the chord mobility at 1~V/cm, 25\,\% with Boltzmann statistics (from 15\,033 to 11\,300~cm$^2$/Vs), is reduced to 19\,\% at $10^{17}$~cm$^{-3}$ (from 12\,251 to 9900) and to 6\,\% at $10^{18}$~cm$^{-3}$ (from 4678 to 4400) [Fig.~\ref{fig:rodefd}(c)]; at zero field the SPM with Pauli blocking agrees with the Fermi--Dirac Rode mobility within 1\,\% (12\,251 and 4678 against 12\,342 and 4704~cm$^2$/Vs). Above $\sim$100~V/cm the hot gas is nondegenerate and the two statistics coincide [Fig.~\ref{fig:rodefd}(c),(d)]. With both e--e scattering and Pauli blocking (ensemble MC, Sec.~\ref{sec:meth-ee}) the energy transfer from $\Gamma$ to L by e--e collisions remains effective, as expected since the L electrons, which receive the energy, remain nondegenerate: at $10^{17}$ and $10^{18}$~cm$^{-3}$ and 0.3--3~kV/cm the chord mobility differs by less than 10\,\% from that with Boltzmann statistics (Appendix~\ref{app:num}); at lower fields the MC cannot resolve the drift velocity. The energy relaxation time at $10^{18}$~cm$^{-3}$ is also unchanged by Pauli blocking (about 40~ps in the ensemble MC, Sec.~\ref{sec:ee}).

\section{Discussion}\label{sec:disc}
\paragraph{Room temperature and design.} The effects of the acoustic bottleneck (the long $\tau_\varepsilon$, the end of the ohmic regime below 1~V/cm and the maximum of $T_n$) are computed at 300~K. At this temperature part of the electrons are thermally in L or above the acoustic-only window (Sec.~\ref{sec:model}), which shortens the effective $\tau_\varepsilon$ and softens these effects without removing them; they become sharper for $x\approx0.14$--0.16 or under tensile strain, where $E_L-E_\Gamma\gtrsim100$~meV. The composition and the strain are therefore design parameters. With $E_g=0.375$~eV at $x=0.14$ the intrinsic density is small compared with the doping of interest (our estimate: $n_i\approx7\times10^{14}$~cm$^{-3}$ at 300~K from the effective densities of states of the model and a Ge-like valence band), so that a model with electrons only is adequate for the n-type layers considered here. In devices with injected or photogenerated holes, such as lasers and photodetectors, the minority holes and Auger recombination, which is strong in narrow-gap semiconductors, become important; they are not included in the present model. A comparable model for holes cannot yet be built on solid ground: the valence-band parameters of the alloy (Luttinger parameters, deformation potentials and alloy scattering of holes) and the hole transport data are still scarce.

\paragraph{Relevance to real samples.} Most results are computed for the relaxed, undoped alloy in the dilute limit, whereas the layers measured so far are compressively strained ($\varepsilon_\parallel\approx-0.4$ to $-0.5\,\%$ \cite{Tien2025,SchulteBraucks2018,Kaul2025}), doped to $10^{17}$--$10^{18}$~cm$^{-3}$ and partly compensated. For the physics discussed here the decisive band parameter is the separation $E_L-E_\Gamma$ [Fig.~\ref{fig:rode}(b)]: it sets the width of the acoustic-only window below the threshold for intervalley phonon absorption and the fraction of electrons in L, and therefore $\tau_\varepsilon$ and the onset of transfer. A strained layer can thus be mapped onto the relaxed alloy with the same $E_L-E_\Gamma$, and Fig.~\ref{fig:bands} shows this mapping. In the model a biaxial compressive strain of $-0.1\,\%$ lowers $E_L-E_\Gamma$ by about 8~meV, while in the relaxed alloy it increases by about 18~meV for each additional percent of Sn (i.e.\ per 0.01 in $x$) [Fig.~\ref{fig:bands}(a)], so that $\varepsilon_\parallel=-0.5\,\%$ is equivalent to about 2\,\% less Sn ($\Delta x\approx-0.02$). Following the arrows of Fig.~\ref{fig:bands}(b), the samples of Refs.~\cite{Tien2025,SchulteBraucks2018,Kaul2025} ($x=0.129$, 0.125 and 0.14) correspond to relaxed alloys with $x\approx0.11$, 0.105 and 0.12 ($E_L-E_\Gamma\approx71$, 64 and 84~meV), still well inside the direct-gap range where the acoustic bottleneck appears; the residual difference comes from the strain dependence of the $\Gamma$ mass, which the comparisons of Fig.~\ref{fig:hall} include explicitly. The position of the crossing is consistent with the cryogenic measurements of Chen \textit{et al.} \cite{Chen2025} on n-MOSFETs: the channel mobility decreases monotonically on cooling for Ge and Ge$_{0.955}$Sn$_{0.045}$ (relaxed), as expected when the electrons condense into L, whereas for Ge$_{0.895}$Sn$_{0.105}$ ($\varepsilon_\parallel=-0.28\,\%$) it rises between 100 and 20~K, as expected when they condense into $\Gamma$. In the model these two channels lie on either side of the crossing, with $E_L-E_\Gamma\approx-49$ and $+40$~meV [diamonds in Fig.~\ref{fig:bands}(a)]. Doping enters through degeneracy, ionized impurities and, above all, e--e scattering: at the densities of these samples the bottleneck is removed (Sec.~\ref{sec:ee}) and degeneracy attenuates it further (Sec.~\ref{sec:fd}), so the dilute-limit results describe lightly doped or photoexcited material rather than the Hall samples. Extended defects, composition fluctuations, interfaces and the compensating p-type background are not included; they add momentum relaxation and possibly new energy-loss channels, which are expected to shorten $\tau_\varepsilon$ [point (iv) of the Implications below].

\paragraph{Limits at high field: impact ionization.}\label{sec:ii} Impact ionization is not included in the model, and, to our knowledge, no measured or computed ionization coefficients have been reported for \GeSn{}: in the GeSn avalanche photodiodes reported so far the multiplication takes place in Si or Ge layers \cite{Finazzi2025}. With a gap of 0.38~eV at $x=0.14$ the threshold is low, but the field at which ionization sets in depends on how fast the ionization rate grows above threshold, which is unknown. To estimate this uncertainty we added to the single-particle MC a Keldysh rate with a threshold between $E_g$ and $1.5E_g$ and either a hard energy dependence, as for Ge, or a soft one, as for GaAs (Appendix~\ref{app:num}). Depending on these choices, the ionization coefficient reaches $10^4$~cm$^{-1}$, where multiplication becomes significant in a micrometer-thick layer, at fields from about 10 to several tens of kV/cm. Below 10~kV/cm ionization changes the drift velocity by less than 3\,\%; between 10 and 20~kV/cm the softest rates raise it by up to 30\,\%, because each ionization returns the electron to the bottom of $\Gamma$, so the results in this range are indicative, and we do not go beyond 20~kV/cm. Only a calculation of the ionization rate on the full band structure, as done with full-band MC for other semiconductors \cite{Zhu2024,Nielsen2023}, can remove this uncertainty. Band-to-band (Zener) tunneling and thermal pair generation, important for such a small gap, are likewise outside the field range considered.

\paragraph{Electron--electron scattering and the dilute limit.} The calculations of Sec.~\ref{sec:ee} show that the acoustic bottleneck is a property of the dilute limit. At the densities of doped layers and devices, $10^{16}$--$10^{18}$~cm$^{-3}$, e--e collisions with the L electrons relax the energy of $\Gamma$ in about 50~ps, and the ohmic regime extends to 60--120~V/cm. In nominally undoped layers, with residual or intrinsic densities ($n_i\approx3\times10^{14}$~cm$^{-3}$ at 300~K for $x=0.12$, our estimate), the energy transfer from $\Gamma$ to the L electrons by e--e collisions, which then give it to the lattice through phonons (Sec.~\ref{sec:ee}), is slower but still faster than the acoustic relaxation: at $10^{14}$--$10^{15}$~cm$^{-3}$ the ohmic regime ends at about 26--42~V/cm (9~V/cm at $10^{12}$~cm$^{-3}$). Densities below $n_i$ ($7\times10^{14}$~cm$^{-3}$ at 300~K for $x=0.14$) describe a unipolar electron gas, as in depleted regions, or the dilute limit of the model; for photoexcited or injected carriers the holes add electron--hole collisions, which are not included. We expect that the bottleneck can survive only where the L valleys are empty and the density is low: at low temperature, or for large $x$ or tensile strain, where $E_L-E_\Gamma\gg k_BT$, the L valleys are almost empty and the $\Gamma$ electrons find no L electrons to give their energy to; photoexcited or injected electrons in lasers and detectors at low density are the natural candidates. In those conditions e--e collisions among $\Gamma$ electrons alone conserve the energy of the $\Gamma$ gas and only thermalize it, and the acoustic $\tau_\varepsilon$ is recovered. Hot-electron effects at a few V/cm in Hall bars or transistors at 300~K are therefore not expected; the overestimate of the measured Hall mobilities by the model (Sec.~\ref{sec:valid}) must have other causes (impurities and compensation, defects, strain, parallel conduction). One of them may be e--e scattering itself: the $\Gamma$--L collisions exchange momentum and drag the light $\Gamma$ electrons, and at 1~V/cm the SPM with e--e gives a drift mobility 8--34\,\% below the single-particle value on the same grid at $10^{16}$--$10^{18}$~cm$^{-3}$ (Sec.~\ref{sec:ee}), an effect absent from the Rode calculation of Fig.~\ref{fig:hall}. The model of e--e scattering has its own limits: Born approximation with static Debye screening, no exchange, no plasmons (which can exchange energy with the electrons and, at high density, couple to the LO phonons), and Pauli blocking combined with e--e scattering only in the ensemble MC.

\paragraph{Implications.} The ratio $\tau_\varepsilon/\tau_m\sim10^6$ of the dilute limit, and $\sim10^2$ with e--e scattering at $10^{17}$~cm$^{-3}$, has several consequences. (i) The distribution of the $\Gamma$ electrons is of the Davydov type, not a heated Maxwellian (Fig.~\ref{fig:dist}), so electron-temperature models do not apply. (ii) Hydrodynamic and energy-balance models describe the drift velocity and the mean energy by the balance equations
\begin{align}
\frac{dv}{dt}&=\frac{eE}{m^*}-\frac{v}{\tau_m(\varepsilon)},\label{eq:hydro-v}\\
\frac{d\varepsilon}{dt}&=eEv-\frac{\varepsilon-\varepsilon_0}{\tau_\varepsilon(\varepsilon)},\label{eq:hydro-e}
\end{align}
where $\varepsilon_0$ is the equilibrium energy. Since $\tau_m\ll\tau_\varepsilon$, for fields that vary slowly on the scale of $\tau_m$ (frequencies well below $1/2\pi\tau_m\approx0.4$~THz) $dv/dt$ can be neglected in Eq.~(\ref{eq:hydro-v}), so the drift velocity follows the field without delay, $v(t)=\mu(\varepsilon(t))\,E(t)$ with $\mu=e\tau_m/m^*$. The mobility, however, depends on the mean energy, which follows the field only with a delay $\tau_\varepsilon$: between $1/2\pi\tau_\varepsilon$ and $1/2\pi\tau_m$ the time dependence of the transport is governed by Eq.~(\ref{eq:hydro-e}) alone. The energy relaxation length $\lambda_\varepsilon=(D\tau_\varepsilon)^{1/2}$ is $\sim0.1$~mm in the dilute limit and $\approx1~\mu$m with e--e at $10^{17}$~cm$^{-3}$ (with the Einstein value $D=k_BT\mu/e$ and the mobility computed with e--e, since $D$ was not computed with e--e), so energy transport is nonlocal in any device. (iii) The noise spectrum and the frequency-dependent mobility have two well separated cut-offs: at $1/2\pi\tau_m\approx0.4$~THz ($\tau_m\approx0.4$~ps) and at $1/2\pi\tau_\varepsilon$, which is about 0.4~MHz in the dilute limit ($\tau_\varepsilon=442$~ns) and about 3~GHz with e--e at $10^{17}$~cm$^{-3}$ ($\tau_\varepsilon\approx50$~ps). (iv) Any additional energy-loss channel of the $\Gamma$ electrons below the threshold, such as disorder-activated optical-phonon scattering or two-phonon processes, acts in parallel with the acoustic phonons: $1/\tau_\varepsilon^{\rm eff}\simeq1/\tau_\varepsilon+1/\tau_x$. The steady-state heating is $\Delta\varepsilon\simeq e\mu_0\tau_\varepsilon^{\rm eff}E^2$ [Eq.~(\ref{eq:hydro-e}) with $v=\mu_0E$], so the field at which it reaches a given value, and the ohmic regime ends, rises as $(\tau_\varepsilon^{\rm eff})^{-1/2}$, like the estimate $E_c^{\rm est}$: a channel ten times faster than the acoustic phonons would raise $E_c$ by a factor of about 3, from 0.5 to about 1.7~V/cm at $x=0.14$. Such a channel matters as soon as $1/\tau_x\gtrsim1/\tau_\varepsilon\approx2\times10^6$~s$^{-1}$, a rate six orders of magnitude below that of the momentum-relaxing collisions ($1/\tau_m\approx3\times10^{12}$~s$^{-1}$), so the microsecond value of the dilute limit is fragile; at device densities, however, e--e scattering already gives $1/\tau_\varepsilon\approx2\times10^{10}$~s$^{-1}$, and a weak extra channel would not change the conclusions. (v) Hall and field-effect mobilities are affected by the bias field only in layers so pure that $n\lesssim10^{12}$~cm$^{-3}$, where the ohmic regime ends at about 9~V/cm. (vi) In lasers and photodetectors, electrons photoexcited or injected into $\Gamma$ cool quickly by intervalley phonon emission only down to the threshold; below it they lose energy only to acoustic phonons and, by e--e collisions, to the L electrons, so at low density their cooling time can approach $\tau_\varepsilon$, much longer than the picosecond cooling of polar III--V semiconductors.

\section{Conclusions}\label{sec:concl}
We have presented a full Boltzmann-equation model of electron transport in direct-gap \GeSn{} that combines first-principles alloy scattering (intra- and intervalley) with the phonon model of Ge, nonparabolic Kane bands and biaxial strain, and solved it with the scattered packet method, Monte Carlo and Rode's method on a common set of rates. Because intravalley optical-phonon scattering is forbidden in the $\Gamma$ valley, the single-particle model predicts that the energy of $\Gamma$ electrons relaxes only through acoustic phonons, on a time scale of order $0.5~\mu$s, with $\tau_\varepsilon/\tau_m\sim10^6$ and an ohmic regime that ends at about 0.5~V/cm. Electron--electron scattering removes this bottleneck at realistic densities: the collisions with the L electrons, which relax through optical and intervalley phonons, and the refilling of the tail above the $\Gamma$--L threshold shorten $\tau_\varepsilon$ to a few nanoseconds at $10^{12}$~cm$^{-3}$ and about 50~ps above $10^{16}$~cm$^{-3}$, keep the valley populations at equilibrium and extend the ohmic regime to 60--120~V/cm above $10^{16}$~cm$^{-3}$. The ratio $\tau_\varepsilon/\tau_m$ remains $\sim10^2$. Degeneracy of the light $\Gamma$ electrons sets in at $\sim10^{17}$~cm$^{-3}$ and lowers the mobility by pushing electrons into L. In the dilute limit the $\Gamma$ distribution is of the Davydov type rather than a heated Maxwellian, and the noise temperature has a sharp maximum of about $5\times10^3$~K at 4~V/cm, a direct signature of the bottleneck. Since $\tau_\varepsilon$ is already a hundred times shorter at $10^{12}$~cm$^{-3}$, the microsecond relaxation can only be observed at lower densities, for instance in depleted regions or under weak photoexcitation; the low-field nonlinearity of the current, the microwave and THz conductivity, the noise temperature and time-resolved photoluminescence of $\Gamma$ electrons can measure $\tau_\varepsilon$ directly.

\begin{acknowledgments}
It is a pleasure to thank Lino Reggiani (formerly at the University of Modena and later at the University of Salento, Italy), who taught me the Monte Carlo method and, with it, much of what I know about hot electrons and noise. I am equally grateful to Jean-Pierre Nougier, Jean-Claude Vaissi\`ere and Laamari Hlou (Universit\'e de Montpellier, France; L.~Hlou is now at Universit\'e Ibn Tofail, K\'enitra, Morocco). At a time when Monte Carlo was becoming the standard tool, they kept developing alternative, deterministic ways of solving the Boltzmann equation, such as the scattered packet method \cite{Nougier1994}, the numerical solution of the coupled hot-electron--hot-phonon equations \cite{Vaissiere1992} and iterative matrix methods \cite{Diyadi2006}, and they taught me how to use them. Without their noise-free view of the Boltzmann equation, the slow relaxation described here would have remained hidden in the statistical noise.
\end{acknowledgments}

\section*{AI Use Disclosure}
The physical model and the numerical methods (single-particle and ensemble Monte Carlo, scattered-packet method, Rode's method) are based on codes written previously by the author and by the colleagues thanked in the Acknowledgments. Claude Opus 5.5 (Anthropic) was used, under the author's direction, to rewrite and extend these codes, to run part of the simulations, to write the scripts that produce the figures, and to draft and revise parts of the text. The author defined every calculation, checked the results against independent methods and limiting cases (Sec.~\ref{sec:taue-master} and Appendix~\ref{app:num}), and verified and approved all numbers, figures and text.

\appendix

\section{Model and parameters}\label{app:model}

The parameters of the model and their sources are listed in Tables~\ref{tab:bands}--\ref{tab:values}.

\subsection{Band structure}
The conduction band is described by three sets of equivalent valleys in the order of the Ge model of Jacoboni \textit{et al.} \cite{Jacoboni1981}: L (4 valleys), $\Gamma$ (1) and X ($\Delta$, 6). At $x=0$, relaxed and at 300~K, the model is identical to that Ge model; for $x>0$ the nonparabolicities are those of Table~\ref{tab:masses} ($\alpha_\Gamma$ and $\alpha_L$ change from the 0.3~eV$^{-1}$ of the Ge model to 1.16 and 0.43~eV$^{-1}$ as $x\to0^+$). This jump at $x=0$ is deliberate: for pure Ge we keep the empirical parameters of Ref.~\cite{Jacoboni1981}, fitted to the measured drift velocity and diffusivity, as a validation of the simulations, while for $x>0$ we use the band-structure values (two-band Kane for $\Gamma$, first-principles for L) that can be followed consistently with $x$; the results of this work ($x\ge0.08$) do not depend on the Ge-model values. Each valley has the Kane dispersion
\begin{equation}
\frac{\hbar^2k^2}{2m_\nu}=\gamma(\varepsilon)=\varepsilon(1+\alpha_\nu\varepsilon),\qquad v=\frac{\hbar k}{m_\nu(1+2\alpha_\nu\varepsilon)},\label{eq:kane}
\end{equation}
with the conductivity mass $m_\nu$ (for L and X, $m_\nu=3/(1/m_l+2/m_t)$) and the density-of-states mass $m_{d,\nu}=(m_lm_t^2)^{1/3}$.

\paragraph{Band edges.} The $\Gamma$ and L edges (measured from the top of the valence band) follow Rainko \textit{et al.} \cite{Rainko2018},
\begin{align}
E_\Gamma(x)&=0.80(1-x)-0.41x-b_\Gamma x(1-x),\\
E_L(x)&=0.66(1-x)+0.09x-b_L x(1-x),
\end{align}
with $b_\Gamma=2.24-4\times10^{-4}T$ and $b_L=0.89-7\times10^{-4}T$~eV, the 300~K ends of Ge (model of Ref.~\cite{Jacoboni1981}) and $\alpha$-Sn \cite{Sewell2025}, and Varshni terms of Ge at other temperatures. The relaxed alloy becomes direct at $x=0.071$ at 300~K [Fig.~\ref{fig:params}(a)] (0.0725 in the 30-band k$\cdot$p model \cite{Song2019}, 0.084 in Ref.~\cite{Sewell2025}). The X valley is kept at the absolute energy of Ge (0.84~eV), since no reliable composition law is available; it lies more than 0.25~eV above the minimum for $x>0.05$. The gap at X computed with the empirical pseudopotential method in Ref.~\cite{Low2012} decreases almost linearly from 0.87 to 0.72~eV between $x=0$ and 0.2, i.e.\ at most 0.12~eV below our value, so that even with that law X would stay more than 0.2~eV above the conduction-band minimum in the range studied here (about 0.24~eV at $x=0.08$ and 0.37~eV at $x=0.14$) and would be weakly populated at the fields considered.

\paragraph{Biaxial strain.} For a layer grown pseudomorphically on a (001) substrate the in-plane strain is $\varepsilon_\parallel=(a_s-a)/a$, with $a$ and $a_s$ the lattice constants of the alloy and of the substrate (negative when compressive). The out-of-plane strain follows from the elastic constants $C_{11}$ and $C_{12}$ of the alloy, $\varepsilon_{zz}=-2C_{12}\varepsilon_\parallel/C_{11}$, and the $\Gamma$ and L edges shift with the relative volume change $2\varepsilon_\parallel+\varepsilon_{zz}$ through the hydrostatic deformation potentials $a_c$ and $a_L$, $\delta E_\Gamma=a_c(2\varepsilon_\parallel+\varepsilon_{zz})$ and $\delta E_L=a_L(2\varepsilon_\parallel+\varepsilon_{zz})$ \cite{Rainko2018} (values in Table~\ref{tab:bands}, linear in $x$); the four L valleys are not split by (001) strain. The $\Gamma$ mass is scaled with the $\Gamma$ gap, as in the two-band Kane model. The shift and splitting of the valence band (deformation potentials $a_v$, $b_v$) are neglected: they cancel in $E_L-E_\Gamma$, which controls the transport, and change only the $\Gamma$ gap used to scale $m_\Gamma$ and $\alpha_\Gamma$, by a few tens of meV (about 5\,\% of $m_\Gamma$) for $|\varepsilon_\parallel|=0.5\,\%$.

\paragraph{Masses and nonparabolicity.} The $\Gamma$ band-edge mass is the empirical-pseudopotential law of Low \textit{et al.} \cite{Low2012} rescaled to the 0.037 of the Ge model at $x=0$; the $\Gamma$ nonparabolicity is the two-band Kane value \cite{Kane1957} $\alpha_\Gamma=(1-m_\Gamma/m_0)^2/E_\Gamma$, which grows from 1.16 ($x\to0^+$) to 4.4~eV$^{-1}$ ($x=0.2$). The L masses and nonparabolicity follow Refs.~\cite{Low2012,Sewell2025,SewellThesis}; X is taken from the Ge model. All values are listed in Table~\ref{tab:masses} and shown in Fig.~\ref{fig:params}.

\begin{figure}
\includegraphics[width=\columnwidth]{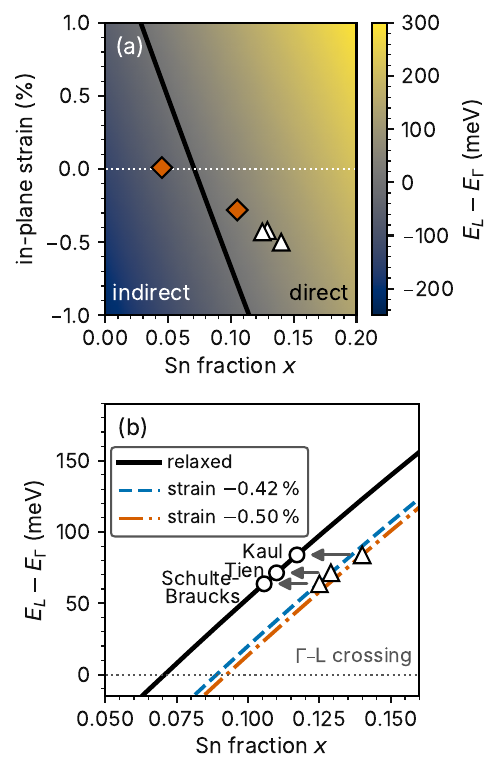}
\caption{Separation $E_L-E_\Gamma$ of biaxially strained (001) \GeSn{} in the model (300~K). (a) Map vs Sn fraction and in-plane strain (negative: compressive); solid line: $\Gamma$--L crossing; triangles: samples of Refs.~\cite{Tien2025,SchulteBraucks2018,Kaul2025}; diamonds: n-MOSFET channels of Ref.~\cite{Chen2025} ($x=0.045$, $+0.01\,\%$ and $x=0.105$, $-0.28\,\%$). (b) $E_L-E_\Gamma$ vs $x$ for the relaxed alloy and for the strains of these samples. Each arrow maps a strained sample (triangle) onto the relaxed alloy with the same $E_L-E_\Gamma$ (circle): $x\approx0.106$, 0.110 and 0.117 for the samples of Schulte-Braucks \textit{et al.}, Tien \textit{et al.} and Kaul \textit{et al.}}\label{fig:bands}
\end{figure}

\begin{figure*}[!t]
\includegraphics[width=\textwidth]{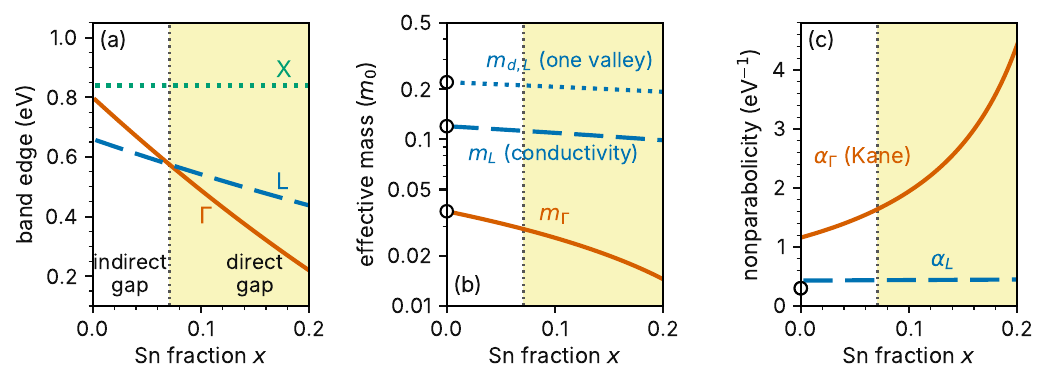}
\caption{Band parameters of the model vs Sn fraction (relaxed, 300~K): (a) conduction-band edges of $\Gamma$ (solid), L (dashed) and X (dotted) from the top of the valence band; (b) effective masses, $m_\Gamma$, conductivity mass $m_L$ and one-valley density-of-states mass $m_{d,L}$ of L; (c) nonparabolicity $\alpha_\Gamma$ (two-band Kane) and $\alpha_L$. Shaded: direct-gap alloy ($x>0.071$, dotted line). Open circles: the Ge model of Ref.~\cite{Jacoboni1981}, used at $x=0$.}\label{fig:params}
\end{figure*}

\subsection{Scattering mechanisms}
\paragraph{Acoustic phonons.} Intravalley acoustic scattering with the deformation potentials of Ge (Table~\ref{tab:phonons}) is treated \emph{inelastically} (see also Ref.~\cite{RodriguezBolivar2005} for holes in Si and Ge): the phonon energy $\hbar uq$ is retained in the energy conservation and the final density of states includes the Kane factor $\gamma'(\varepsilon')=1+2\alpha\varepsilon'$. The total rate tends to the usual elastic equipartition rate, so the low-field mobility changes little (by at most 2\,\% in Ge); the inelasticity is essential for the energy balance of the $\Gamma$ electrons. In the elastic approximation (used, e.g., in Ref.~\cite{DasThesis}), $\Gamma$ electrons below $E_L-E_\Gamma-\hbar\omega_{\Gamma L}$, where intervalley absorption becomes possible, cannot exchange energy at all.

\paragraph{Optical and intervalley phonons.} Intravalley nonpolar optical scattering is present in L (5.5$\times10^8$~eV/cm) and absent in $\Gamma$ (symmetry-forbidden at zeroth and first order \cite{Liu2013,FischettiLaux1996}) and in X (as in Ref.~\cite{Jacoboni1981}). In $\Gamma$ the lowest allowed optical coupling is of second order in the wave vectors (proportional to $Kq$, with $\mathbf K=\mathbf k+\mathbf k'$ and $\mathbf q=\mathbf k'-\mathbf k$) and appears only in the spin-flip part of the scattering matrix, with coefficients up to 4.35~eV\,nm \cite{Liu2013}. Even with the largest coefficient the effective deformation potential in the acoustic-only window is $\sim10^6$~eV/cm, the mean optical-phonon emission rate of the $\Gamma$ electrons is $\approx2\times10^4$~s$^{-1}$, and its contribution to $1/\tau_\varepsilon$ is about 1\,\% of the acoustic one at $x=0.14$; we neglect it. Intervalley couplings ($\Gamma$--L, L--L, L--X, $\Gamma$--X, X--X g and f) are those of Ge \cite{Jacoboni1981}; the $\Gamma$--L value, $2\times10^8$~eV/cm, agrees with the zeroth-order symmetry analysis of Ref.~\cite{Liu2013} ($1.82\times10^8$~eV/cm) and with the first-principles value $2.03\times10^8$~eV/cm of Ref.~\cite{Sewell2025spin}. All phonon energies are scaled by $(1-0.153x)$, the measured shift of the Ge--Ge Raman mode \cite{Tanner2021}.

\paragraph{Alloy scattering.} Following Sewell and Murphy-Armando \cite{Sewell2025}, the alloy scattering rate from valley $\alpha$ is
\begin{equation}
\Gamma^{\rm all}_\alpha(\varepsilon)=\frac{2\pi}{\hbar}\,x(1-x)\,\frac{a^3}{8}\sum_\beta Z_{\alpha\beta}\,|V_{\alpha\beta}|^2\,\rho_\beta(\varepsilon-\Delta_{\beta\alpha}),\label{eq:alloy}
\end{equation}
where $V_{\alpha\alpha}$ are the intravalley and $V_{\alpha\beta}$ the intervalley potentials (Table~\ref{tab:alloy}), $Z_{\alpha\beta}$ the number of final valleys (L$\to$L$'$ 3, L$\to\Gamma$ 1, $\Gamma\to$L 4, $\Gamma\to$X 6, X$\to\Gamma$ 1, L$\to$X 6, X$\to$L 4, X$\to$X$'$ 1 for the g and 4 for the f term), and $\rho_\beta$ the density of states of one valley as defined in Eq.~(2) of Ref.~\cite{Sewell2025}. Scattering is elastic and isotropic; the same $V$ is used in both directions, which ensures detailed balance. The intervalley terms, in particular $\Gamma$--L, dominate near the indirect-to-direct crossover, where $E_L=E_\Gamma$ ($x=0.071$ in the relaxed alloy) and the $\Gamma$ and L final states are both available at low energy, and produce the mobility minimum (Fig.~\ref{fig:rode}). We take the normalization of Ref.~\cite{Sewell2025} literally (their $\rho_\beta$ is twice the per-spin density of states); this choice gives a minimum mobility of 484~cm$^2$/Vs against their 510, whereas the per-spin reading would give 874~cm$^2$/Vs. In the common form $\Gamma^{\rm all}=(3\pi^3/8\hbar)\,\Omega_0\,x(1-x)\,U^2\rho(\varepsilon)$, with $\Omega_0=a^3/4$ the volume per atom and $\rho$ the per-spin density of states, Eq.~(\ref{eq:alloy}) corresponds to $U=|V|\sqrt{16/(3\pi^2)}$ (Table~\ref{tab:alloy}). The L--X and X--X terms act only above the X edge, 0.34~eV above L at $x=0.14$: they leave the low-field mobility unchanged and the drift velocity unchanged up to 5~kV/cm, and lower it by 0.1--0.5\,\% at 10~kV/cm and by 2.4--6.5\,\% at 20~kV/cm ($x=0.16$--0.10), almost entirely through L$\to$X scattering of the hot L electrons. Reference~\cite{Sewell2025} gives the X--X potentials at X and halfway to X ($|V|=0.34$ and 0.28~eV for g and f); we use those at X, consistently with the intravalley $V_X$; the other set changes the drift velocity by less than 0.01\,\%.

\paragraph{Ionized impurities.} Brooks--Herring scattering \cite{ChattopadhyayQueisser1981} with the static dielectric constant $\kappa(x)$, Debye (or Thomas--Fermi for degenerate statistics) screening. The results shown here assume uncompensated donors ($N_D=n$, $N_A=0$). Real layers have a p-type background that grows with $x$ \cite{Giunto2023,SchulteBraucks2018}; at fixed $n$ a compensating acceptor density $N_A$ raises the density of ionized centers from $n$ to $n+2N_A$ ($N_D=n+N_A$), so the computed mobilities of doped layers are upper bounds.

\begin{table*}[!tbp]
\small
\caption{Band edges and strain parameters. S: value from the source; D: derived from the source with a standard law; A: assumption. Energies in eV, $T$ in K.}\label{tab:bands}
\begin{ruledtabular}
\begin{tabular}{p{3.3cm}p{6.9cm}cp{5.2cm}}
Quantity & Value / law & Type & Source\\
\hline
$E_\Gamma(x)$ & $0.80(1-x)-0.41x-b_\Gamma x(1-x)$, $b_\Gamma=2.24-4\times10^{-4}T$ & S+D & \cite{Rainko2018}, Table~1; ends: Ge \cite{Jacoboni1981}, $\alpha$-Sn \cite{Sewell2025}\\
$E_L(x)$ & $0.66(1-x)+0.09x-b_L x(1-x)$, $b_L=0.89-7\times10^{-4}T$ & S+D & \cite{Rainko2018}, Table~1\\
$E_X$ & 0.84 (absolute, all $x$) & A & Ge value \cite{Jacoboni1981}\\
Varshni, $\Gamma$ (Ge) & $\alpha=5.82\times10^{-4}$~eV/K, $\beta=296$~K & S & \cite{Rainko2018}\\
Varshni, L (Ge) & $\alpha=4.774\times10^{-4}$~eV/K, $\beta=235$~K & S & \cite{Rainko2018}\\
$\Gamma$--L crossing (relaxed, 300~K) & $x=0.071$ & D & this model; 0.0725 \cite{Song2019}, 0.084 \cite{Sewell2025}\\
$a_c$ ($\Gamma$) & $-8.24$ (Ge), $-6.0$ (Sn), linear & S & \cite{Rainko2018}\\
$a_L$ (L) & $-1.54$ (Ge), $-2.14$ (Sn), linear & S & \cite{Rainko2018}\\
$C_{11}$, $C_{12}$ (GPa) & 128.53, 48.26 (Ge); 69, 29.3 (Sn), linear & S & \cite{Rainko2018}\\
Strain shifts & $\delta E_{\Gamma,L}=a_{c,L}(2\varepsilon_\parallel+\varepsilon_{zz})$, $\varepsilon_{zz}=-2C_{12}\varepsilon_\parallel/C_{11}$ & S & \cite{Rainko2018}, Eq.~(5)\\
X under strain & not shifted, not split & A & --\\
\end{tabular}
\end{ruledtabular}
\end{table*}

\begin{table*}[!tbp]
\small
\caption{Effective masses (units of $m_0$) and nonparabolicity $\alpha$ (eV$^{-1}$). Type as in Table~\ref{tab:bands} (S: from the source; D: derived; A: assumption).}\label{tab:masses}
\begin{ruledtabular}
\begin{tabular}{p{3.3cm}p{6.9cm}cp{5.2cm}}
Quantity & Value / law & Type & Source\\
\hline
$m_\Gamma(x)$ & $(0.04202-0.1299x+0.009216x^2)\times0.037/0.04202$, $\times E_\Gamma/E_\Gamma^{(0)}$ under strain & S+D & \cite{Low2012}, Table~IV; Ge end \cite{Jacoboni1981}\\
$\alpha_\Gamma(x)$ & $(1-m_\Gamma)^2/E_\Gamma$ (two-band Kane) & D/A & \cite{Kane1957}; Ge model uses 0.3 \cite{Jacoboni1981}\\
$m_l$ (L) & 1.588 & S & \cite{Low2012,Jacoboni1981}\\
$m_t$ (L) & $0.082(1-x)+0.008x$ & D/A & Ge \cite{Jacoboni1981}; $\alpha$-Sn \cite{Sewell2025}; linear law assumed\\
$\alpha_L$ & $0.43(1-x)+0.52x$ & S & \cite{SewellThesis}, p.~87\\
$m_l$, $m_t$ (X) & 1.353, 0.288 & A & Ge \cite{Jacoboni1981}\\
$\alpha_X$ & 0.3 & A & Ge \cite{Jacoboni1981}\\
\end{tabular}
\end{ruledtabular}
\end{table*}

\begin{table*}[!tbp]
\small
\caption{Lattice, elastic and phonon parameters. Phonon energies $\hbar\omega$ in meV at $x=0$, all multiplied by $(1-0.153x)$ \cite{Tanner2021}; coupling constants $D$ in $10^8$~eV/cm; $Z_f$ = number of final valleys. Type as in Table~\ref{tab:bands} (S: from the source; D: derived; A: assumption).}\label{tab:phonons}
\begin{ruledtabular}
\begin{tabular}{p{3.3cm}p{6.9cm}cp{5.2cm}}
Quantity & Value & Type & Source\\
\hline
Lattice constant $a$ (\AA) & $5.6579(1-x)+6.4890x-0.041x(1-x)$ & S & \cite{Rainko2018}, Table~1, Eq.~(9)\\
Density $\rho$ (kg/m$^3$) & $5327(1-x)+5769x$ & D (Vegard) & Ge \cite{Jacoboni1981}\\
Sound velocity $u$ (m/s) & $5400\,[C_{11}(x)\rho_{\rm Ge}/(C_{11}^{\rm Ge}\rho(x))]^{1/2}$ & D & \cite{Jacoboni1981,Rainko2018}\\
Dielectric constant $\kappa$ & $16.2(1-x)+24x$ & A & --\\
Acoustic deformation potential & L 11.0, $\Gamma$ 5.0, X 9.0 eV & S & \cite{Jacoboni1981}\\
Intravalley optical, L & $D=5.5$, $\hbar\omega=37.0$ & S & \cite{Jacoboni1981}\\
Intravalley optical, $\Gamma$ & forbidden & S & \cite{Liu2013,FischettiLaux1996,SewellThesis}\\
L--L (Z$_f$ 3) & $D=3.0$, $\hbar\omega=27.6$; $D=0.2$, $\hbar\omega=10.3$ & S & \cite{Jacoboni1981}\\
L--$\Gamma$ / $\Gamma$--L & $D=2.0$, $\hbar\omega=27.6$ & S & \cite{Jacoboni1981}; cf.\ \cite{Liu2013,Sewell2025spin}\\
L--X & $D=4.06$, $\hbar\omega=27.6$ & S & \cite{Jacoboni1981}\\
$\Gamma$--X & $D=10.0$, $\hbar\omega=27.6$ & S & \cite{Jacoboni1981}\\
X--X g (Z$_f$ 1) & $D=0.488,\,0.79,\,9.5$; $\hbar\omega=5.61,\,8.61,\,37.04$ & S & \cite{Jacoboni1981}\\
X--X f (Z$_f$ 4) & $D=0.283,\,1.94,\,1.69$; $\hbar\omega=9.92,\,28.03,\,32.78$ & S & \cite{Jacoboni1981}\\
x dependence of $D$ & none & A & --\\
Polar optical & none (nonpolar crystal) & S & --\\
\end{tabular}
\end{ruledtabular}
\end{table*}

\begin{table*}[!tbp]
\caption{Alloy scattering potentials (eV) of Ref.~\cite{Sewell2025} with the $x$ dependence of Ref.~\cite{SewellThesis} (Tables 6.2, 7.3 and 7.4), and values at $x=0.12$. In the simulations the potential enters as $U=|V|\sqrt{16/(3\pi^2)}$ (Appendix~\ref{app:model}, alloy scattering).}\label{tab:alloy}
\begin{ruledtabular}
\begin{tabular}{lll}
Term & $V(x)$ & $|V|$ at 0.12\\
\hline
$\Gamma$ (intra) & $-3.48-2.277x+4.984x^2$ & 3.68\\
L (intra) & $-2.157+0.433x-0.463x^2$ & 2.11\\
X (intra) & $-0.76$ & 0.76\\
L--$\Gamma$ & $2.927+0.072x-1.15x^2$ & 2.92\\
L--L$'$ & $1.629-0.433x$ & 1.58\\
$\Gamma$--X & $1.73-0.361x+0.031x^2$ & 1.69\\
L--X & $0.838-0.214x+0.069x^2$ & 0.81\\
X--X$'$, g & $-0.47$ & 0.47\\
X--X$'$, f & $0.23$ & 0.23\\
\end{tabular}
\end{ruledtabular}
\end{table*}

\begin{table*}[!tbp]
\small
\caption{Parameters of the model at selected compositions (relaxed, 300~K): valley offsets from the conduction-band minimum, fundamental gap, masses, nonparabolicity and lattice quantities of the model.}\label{tab:values}
\begin{ruledtabular}
\begin{tabular}{lccccccc}
$x$ & \multicolumn{1}{c}{0.06} & \multicolumn{1}{c}{0.08} & \multicolumn{1}{c}{0.10} & \multicolumn{1}{c}{0.12} & \multicolumn{1}{c}{0.14} & \multicolumn{1}{c}{0.16} & \multicolumn{1}{c}{0.20}\\
\hline
$E_\Gamma-E_{\min}$ (eV) & 0.020 & 0 & 0 & 0 & 0 & 0 & 0\\
$E_L-E_{\min}$ (eV) & 0 & 0.017 & 0.054 & 0.089 & 0.123 & 0.156 & 0.218\\
$E_X-E_{\min}$ (eV) & 0.253 & 0.293 & 0.352 & 0.409 & 0.465 & 0.519 & 0.621\\
$E_g$ (eV) & 0.587 & 0.547 & 0.488 & 0.431 & 0.375 & 0.321 & 0.219\\
$m_\Gamma$ & 0.0302 & 0.0279 & 0.0256 & 0.0234 & 0.0211 & 0.0189 & 0.0144\\
$\alpha_\Gamma$ (eV$^{-1}$) & 1.55 & 1.73 & 1.94 & 2.21 & 2.55 & 2.99 & 4.44\\
$m_L$ (cond.) & 0.1136 & 0.1115 & 0.1093 & 0.1072 & 0.1051 & 0.1030 & 0.0987\\
$m_{d,L}$ & 0.212 & 0.209 & 0.207 & 0.204 & 0.201 & 0.198 & 0.193\\
$a$ (\AA) & 5.705 & 5.721 & 5.737 & 5.753 & 5.769 & 5.785 & 5.818\\
$\rho$ (kg/m$^3$) & 5354 & 5362 & 5371 & 5380 & 5389 & 5398 & 5415\\
$u$ (m/s) & 5311 & 5282 & 5252 & 5222 & 5192 & 5162 & 5102\\
$\hbar\omega_{\rm op}$, L (meV) & 36.7 & 36.5 & 36.4 & 36.3 & 36.2 & 36.1 & 35.9\\
\end{tabular}
\end{ruledtabular}
\end{table*}

\section{Numerical details}\label{app:num}
\begin{table}[!htbp]
\caption{SPM ($240\times48$) and single-particle MC for relaxed \GeSn{} at 300~K, no impurities: field $E$ (kV/cm), drift velocity $v$ (m/s; MC standard error in parentheses), fraction of electrons in $\Gamma$, $n_\Gamma/n$, and mean energy $\langle\varepsilon\rangle$ (meV, from the $\Gamma$ edge).}\label{tab:mcspm}
\begin{ruledtabular}
\begin{tabular}{llcccccc}
 & & \multicolumn{2}{c}{$v$} & \multicolumn{2}{c}{$n_\Gamma/n$} & \multicolumn{2}{c}{$\langle\varepsilon\rangle$}\\
$x$ & $E$ & SPM & MC & SPM & MC & SPM & MC\\
\hline
0.12 & 1 & 3572 & 3509 (67) & 0.080 & 0.080 & 126.0 & 125.9\\
 & 3 & 8966 & 9048 (81) & 0.064 & 0.063 & 133.1 & 133.2\\
 & 10 & 18\,297 & 18\,393 (72) & 0.039 & 0.038 & 179.3 & 180.7\\
 & 20 & 20\,895 & 20\,859 (101) & 0.030 & 0.030 & 258.0 & 259.4\\
0.14 & 1 & 3339 & 3416 (73) & 0.114 & 0.111 & 157.1 & 157.2\\
 & 3 & 8249 & 8255 (113) & 0.089 & 0.087 & 164.7 & 164.9\\
 & 10 & 17\,065 & 17\,123 (74) & 0.052 & 0.050 & 209.4 & 210.8\\
 & 20 & 19\,720 & 19\,724 (87) & 0.037 & 0.037 & 287.9 & 290.2\\
\end{tabular}
\end{ruledtabular}
\end{table}

\begin{table}[!htbp]
\caption{Electron impact ionization coefficient $\alpha$ (cm$^{-1}$) from the single-particle MC with a Keldysh rate, for relaxed \GeSn{} at $x=0.14$ and 300~K. A zero means no ionization event in the simulated time (about 100~ns); the value marked $^*$ comes from a single event.}\label{tab:ii}
\begin{ruledtabular}
\begin{tabular}{lccccc}
$\varepsilon_{th}$ & $a$ & 3~kV/cm & 10~kV/cm & 20~kV/cm & 50~kV/cm\\
\hline
$E_g$ & 2 & 220 & $5.3\times10^3$ & $4.3\times10^4$ & $2.1\times10^5$\\
$1.2E_g$ & 2 & 12$^*$ & $1.6\times10^3$ & $2.9\times10^4$ & $1.8\times10^5$\\
$1.5E_g$ & 2 & 0 & 26 & $1.5\times10^3$ & $3.9\times10^4$\\
$E_g$ & 4 & 0 & 45 & $1.2\times10^3$ & $1.4\times10^4$\\
$1.2E_g$ & 4 & 0 & 0 & 76 & $2.0\times10^3$\\
$1.5E_g$ & 4 & 0 & 0 & 0 & 89\\
\end{tabular}
\end{ruledtabular}
\end{table}

\paragraph{SPM and MC implementation.} In the SPM, $C$ lets at most one collision occur per step, with probability $1-e^{-\Gamma\Delta t}$ shared among the mechanisms in proportion to their rates, and $V$ moves the carriers with the fluxes of the force through the cell faces (computed with the second-order Lax--Wendroff scheme to avoid numerical diffusion, with a time step such that the population moves by at most half a cell per step, i.e.\ Courant number $\le0.5$). The angular dependence of each scattering mechanism is expanded in Legendre polynomials of the scattering angle, so that $C$ factorizes into an energy part and an angular part, and the emission and absorption probabilities between two cells obey detailed balance exactly. Steady states are obtained as the eigenvector of $P$ with eigenvalue 1 by a preconditioned iterative (Krylov) solver, transients by repeated application of $P$, and correlation functions by propagating with $P$ the initial fluctuation $(A-\langle A\rangle)f$ of an observable $A$; the relaxation modes, with their times $\tau_k$ and weights in the diffusion coefficient, follow from an Arnoldi decomposition of $P^s$ \cite{KuhnReggianiVarani1992}. Besides the steady states, the SPM gives the relaxation rates directly as eigenvalues of the linear operator, the diffusion and noise spectra from the same propagator, including the very low-frequency part associated with the slow mode, and the distribution function without statistical noise over many decades. The single-particle MC uses self-scattering and gives drift velocity, mean energy, valley populations and the velocity autocorrelation function (time-step mode, 10~fs); degenerate statistics are treated with the Bosi--Jacoboni iteration \cite{BosiJacoboni1976} or with an ensemble with the Lugli--Ferry rejection \cite{LugliFerry1985}.

\paragraph{e--e collision law and Pauli blocking.} For the nonparabolic bands the parabolic angular law only proposes the direction of the exchanged wave vector $\mathbf q$; $|\mathbf q|$ is fixed by exact energy conservation and the event is weighted by the ratio of the golden-rule densities, so that detailed balance holds for any band (without the weight a $\Gamma$ electron of \GeSn{} lost 0.015\,$k_BT$ per $\Gamma$--L collision against an equilibrium partner and the gas cooled below the lattice temperature). In the SPM Pauli blocking acts in the collision step (rejected transitions leave the electron in its cell), with the occupation solved self-consistently; in the MC it is treated by the Bosi--Jacoboni iteration. e--e scattering and Pauli blocking cannot be combined in the SPM; their combination is computed with the many-body ensemble MC (2000 electrons, time step 10~fs, 500~ps warm-up and 300~ps of averaging, Pauli blocking on a $64\times32$ grid per valley, no impurities), in which pairs of electrons of the ensemble collide. With e--e and Pauli blocking, at $10^{17}$~cm$^{-3}$ the chord mobility at 0.3, 1 and 3~kV/cm is $5881\pm91$, $1403\pm6$ and $370\pm3$~cm$^2$/Vs, against $5968\pm68$, $1440\pm22$ and $375\pm3$ with e--e and Boltzmann statistics in the same ensemble; at $10^{18}$~cm$^{-3}$ it is $6826\pm54$, $2093\pm8$ and $486\pm2$, against $6279\pm106$, $2157\pm18$ and $491\pm2$.

\paragraph{SPM grid and time step.} Near the top of the grid the $\Gamma\to$L alloy rate exceeds $10^{15}$~s$^{-1}$, so the time step must be $\Delta t\le0.2$~fs (the collision probability per step must stay below one). The cells where $\Gamma\Delta t\approx0.2$ lie at the top of the grid and are practically empty at the fields considered. Halving the time step ($\Delta t=0.1$~fs, $x=0.14$, $240\times48$) changes $v/E$ by less than 0.01\,\% up to 1~kV/cm and by 0.12 and 0.26\,\% at 10 and 20~kV/cm, the $\Gamma$ fraction by less than $10^{-4}$ and the slowest mode by 0.01\,\%: the neglect of a second collision within one step has no effect on the results, and the MC, which has no time step, agrees with the SPM within 2.3\,\% up to 20~kV/cm (Table~\ref{tab:mcspm}). The slowest mode is then $\sim10^{9}$--$10^{10}$ steps long, but the steady state is an eigenvector of $P$ and does not require following it in time. Detailed balance is imposed also on the intervalley alloy terms, so the zero-field steady state is the Maxwell--Boltzmann distribution on the cells to machine precision. Grid: $240\times48$ cells per valley for the single-particle results and $120\times24$ for the calculations with e--e scattering and Fermi--Dirac statistics, $6\times6$ sub-points, $L_{\max}=4N_\mu$. Halving the grid ($120\times24$) changes $v/E$ at $x=0.14$ by less than 0.5\,\% up to 3~V/cm, by up to 2.5\,\% at 5--20~V/cm and by up to 6\,\% at 50--300~V/cm, near the onset of the transfer to L, and the $\Gamma$ fraction by less than 0.003 in absolute value; the results with e--e scattering on the coarser grid carry this uncertainty.

\paragraph{Monte Carlo statistics and SPM discretization.} At zero field the distribution is isotropic and the dominant alloy scattering is elastic, so in the dilute limit the energy relaxation is described by the master equation~(\ref{eq:master}) for energy shells, without angular variables. On meshes of 0.1, 0.05 and 0.025~meV ($x=0.14$, relaxed, 300~K, no impurities) its slowest mode has $\tau=446$, 442 and 441~ns and the integral time of the energy autocorrelation function is 347, 345 and 344~ns. In the MC, about $5\times10^{8}$ flights are needed for a 5\,\% statistical error on the drift velocity at 1~kV/cm. A naive SPM, with first-order upwind fluxes for the flight and the final energy of an inelastic acoustic collision assigned to a whole energy shell, fails in \GeSn{}. The numerical energy step of an acoustic collision is then the shell width, a few meV, instead of $\hbar uq<1$~meV, and the resulting artificial energy diffusion dominates the physical one, which is extremely weak. The slowest energy mode is then set by the grid, not by the physics: it grows linearly with the number of shells (41--353~ns for 120--960 shells, against 442~ns from the master equation) instead of converging; the mobility is 5\,\% too low already at 0.01~V/cm, and the drift velocities are 5--15\,\% below the MC above 1~kV/cm. We therefore treat the acoustic energy exchange as a Fokker--Planck (Davydov) jump between adjacent shells, which keeps the mean and the variance of the true energy change, and use second-order Lax--Wendroff fluxes. The slowest zero-field mode at $x=0.14$ is then 430, 431, 437 and 439~ns with 120, 240, 480 and 960 shells (master equation: 442~ns), the zero-field mobility is 15\,094~cm$^2$/Vs ($240\times48$, Rode 15\,155), and the drift velocity agrees with the MC within its statistical error at 1, 10 and 20~kV/cm (3339, 17\,065 and 19\,720~m/s against $3416\pm73$, $17\,123\pm74$ and $19\,724\pm87$; Table~\ref{tab:mcspm}). The MC is thus an independent check of the SPM at $E\gtrsim1$~kV/cm (steady state, distribution, diffusion) and, with a starting distribution taken from the SPM, of the transients at lower fields.

\begin{figure}
\includegraphics[width=\columnwidth]{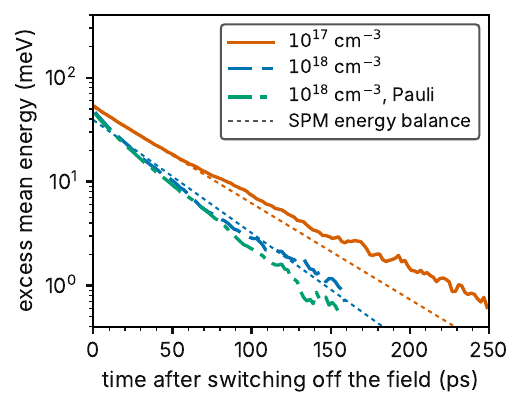}
\caption{Zero-field relaxation of the mean energy with e--e scattering (ensemble MC, $x=0.14$, 300~K, no impurities): excess of $\langle\varepsilon\rangle$ over its equilibrium value after heating at 1~kV/cm, mean of 24 runs of 2000 electrons, in 2~ps bins; curves stop where the statistical noise (about 0.2~meV) dominates. Dotted lines: exponential decay with the times of the SPM energy balance (47 and 40~ps at $10^{17}$ and $10^{18}$~cm$^{-3}$), drawn from the MC value at 20~ps.}\label{fig:eerelax}
\end{figure}

\paragraph{Electron--electron scattering.} In the SPM the collisions are those of an electron against the current distribution of the others (the background), expanded in Legendre moments; we use the background to order 1 (with its drift; order 16 changes the results by less than 2\,\%). The operator therefore depends on the solution: the background is updated with the computed steady state and the operator rebuilt until self-consistency, and Anderson acceleration (a quasi-Newton mixing of the last iterates) reaches the fixed point in 3--7 updates of the operator. Number of electrons and energy are conserved (energy to $10^{-4}$ per step); momentum is not conserved exactly by the discretized operator (a few percent of the friction, i.e.\ about 1\,\% of the mobility, against the 12--37\,\% reduction due to the $\Gamma$--L drag, Sec.~\ref{sec:ee}). In the MC the partners are drawn from a sample of $2\times10^4$ states recorded in the previous run, the procedure being iterated from equilibrium partners (six iterations here) \cite{JacoboniLugli1989}. In GaAs at $10^{17}$~cm$^{-3}$ the two methods give the same trends, the SPM effect being about twice the MC one at 1--5~kV/cm. In \GeSn{} the SPM with e--e is grid-converged within 2\,\% up to 100~V/cm at $10^{17}$ and $10^{18}$~cm$^{-3}$ (120 and 240 shells: 9743 and 9593~cm$^2$/Vs at 100~V/cm and $10^{17}$~cm$^{-3}$), but not in the transfer region: from 300~V/cm to 3~kV/cm the $240\times48$ grid lowers the mobility by 4--8\,\% at $10^{17}$ and $10^{18}$~cm$^{-3}$ and by up to 25\,\% at $10^{16}$~cm$^{-3}$ near the onset (300~V/cm: 4002 and 3017~cm$^2$/Vs, MC $3169\pm230$). The MC values lie within this grid spread (e.g.\ $10^{17}$~cm$^{-3}$, 1~kV/cm: SPM 1473 and 1352, MC $1423\pm33$), so in the transfer region the SPM curves with e--e carry an uncertainty of about 5--10\,\% (25\,\% at the onset for $10^{16}$~cm$^{-3}$) and the MC is the reference. At $10^{17}$~cm$^{-3}$ the MC with e--e gives $8400\pm1700$, $8300\pm1000$, $6250\pm140$, $1423\pm33$ and 380~cm$^2$/Vs at 30, 100, 300, 1000 and 3000~V/cm, against 10\,609, 9743, 6190, 1473 and 380 from the SPM ($120\times24$; $240\times48$: 10\,654, 9593 and 5808 at 30, 100 and 300~V/cm), and 174 against 180~cm$^2$/Vs at 10~kV/cm. At 100~V/cm the MC uncertainty is that of the iteration on the partners (the six iterations scatter by $\pm1000$~cm$^2$/Vs, more than the statistical error of each); at $10^{16}$ and $10^{18}$~cm$^{-3}$ they scatter around $1.05\times10^4$ and $1.07\times10^4$~cm$^2$/Vs (SPM 10\,508 and 8767). Near the velocity maximum the MC with e--e gives $1.87\times10^6$, $1.42\times10^6$ and $1.14\times10^6$~cm/s at 0.3, 1 and 3~kV/cm for $10^{17}$~cm$^{-3}$, $2.21\times10^6$ and $1.56\times10^6$~cm/s at 1 and 3~kV/cm for $10^{18}$~cm$^{-3}$ (SPM peak $2.15\times10^6$~cm/s near 1~kV/cm), and $9.5\times10^5$ and $5.8\times10^5$~cm/s at 0.3 and 1~kV/cm for $10^{16}$~cm$^{-3}$ (SPM peak $1.2\times10^6$~cm/s near 300~V/cm, where the SPM depends on the grid). The outer iteration is stopped when $\sum_i|f_i^{(k+1)}-f_i^{(k)}|<3\times10^{-9}$, where $f_i^{(k)}$ is the population of cell $i$ after iteration $k$, normalized to $\sum_if_i=1$; below about $10^{-9}$ this change is dominated by round-off errors and cannot be reduced further. The Green--Kubo coefficients with e--e (which require the fluctuations of the background, i.e.\ the linearized binary operator) are not implemented: the diffusion and noise of Sec.~\ref{sec:results} are single-particle results. Energy relaxation with e--e scattering was also checked with the ensemble MC (24 independent runs of 2000 electrons per case): the electrons are heated at 1~kV/cm for 100~ps, the field is switched off and $\langle\varepsilon\rangle(t)$ is followed for 250--400~ps (Fig.~\ref{fig:eerelax}). With an initial excess energy of about 50~meV, an exponential fit to the equilibrium value between 20 and 150~ps gives $54\pm2$~ps at $10^{17}$~cm$^{-3}$ ($58\pm4$~ps between 30 and 200~ps), and $44\pm4$~ps at $10^{18}$~cm$^{-3}$ with Boltzmann statistics and $36\pm5$~ps with Pauli blocking (equilibrium value taken as the plateau between 300 and 400~ps; errors estimated from the spread of the fits obtained by omitting one run at a time).

\paragraph{Consistency between the methods.} Table~\ref{tab:mcspm} compares the SPM and the single-particle MC at 1, 3, 10 and 20~kV/cm for $x=0.12$ and 0.14. The drift velocities agree within 2.3\,\%, about one MC standard error (0.4--2\,\%), the $\Gamma$ fractions within 0.003 (absolute difference) and the mean energies within 2.3~meV. At zero field the SPM chord mobility at 0.01~V/cm agrees with the Rode mobility within 1\,\% for $x=0.10$--0.16 (2001/2019, 6625/6671, 15\,094/15\,155 and 24\,042/24\,107~cm$^2$/Vs).

\paragraph{Impact ionization test.} The ionization rate added to the single-particle MC (Sec.~\ref{sec:ii}) has the Keldysh form $P\,[(\varepsilon-\varepsilon_{th})/\varepsilon_{th}]^{a}$ in all valleys, with energies measured from the $\Gamma$ minimum and threshold $\varepsilon_{th}=E_g$, $1.2E_g$ or $1.5E_g$ ($E_g=0.375$~eV at $x=0.14$). The hard law, $P=10^{12}$~s$^{-1}$ and $a=4$, has the parameters that reproduce the measured coefficients of Ge in the same code; the soft one, $P=10^{14}$~s$^{-1}$ and $a=2$, is typical of GaAs. Table~\ref{tab:ii} gives the resulting electron ionization coefficient. Up to 10~kV/cm the drift velocity differs by less than 3\,\% among the variants; at 20~kV/cm the two softest rates ($a=2$ with $\varepsilon_{th}=E_g$ and $1.2E_g$) raise it by 11--32\,\%.

\bibliography{gesn_prb}

\end{document}